\documentclass[sigconf]{aamas}

\usepackage{balance} % for balancing columns on the final pageer
\usepackage{multirow}
\usepackage{amsmath}
\usepackage{booktabs}
\usepackage{array}
\usepackage{tabularx}
\usepackage{tikz}
\usetikzlibrary{arrows.meta, calc}
\makeatletter
\gdef\@copyrightpermission{
  \begin{minipage}{0.2\columnwidth}
   \href{https://creativecommons.org/licenses/by/4.0/}{\includegraphics[width=0.90\textwidth]{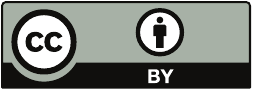}}
  \end{minipage}\hfill
  \begin{minipage}{0.8\columnwidth}
   \href{https://creativecommons.org/licenses/by/4.0/}{This work is licensed under a Creative Commons Attribution International 4.0 License.}
  \end{minipage}
  \vspace{5pt}
}
\makeatother

\setcopyright{ifaamas}
\acmConference[AAMAS 2027]{Proc.\@ of the 26th International Conference
on Autonomous Agents and Multiagent Systems (AAMAS 2027)}{3--7 May 2027}{Hanoi, Vietnam}{M.~Baldoni, F.~Fang, W.~Yeoh, N.~Yorke-Smith (eds.)}
\copyrightyear{2027}
\acmYear{2027}
\acmDOI{}
\acmISBN{}

\acmSubmissionID{579}

\submissionType{Research Paper Track}
\title{Multi-Level Fault Diagnosis for LLM-based Multi-Agent Systems}

\author{Wenbo Wu}
\affiliation{
  \institution{University of Southampton}
  \city{Southampton}
  \country{UK}}
\email{wenbo.wu@soton.ac.uk}

\author{Xiaotao Shan}
\affiliation{
  \institution{University of Bristol}
  \city{Bristol}
  \country{UK}}
\email{jy21582@bristol.ac.uk}

\author{Yizhou Ma}
\affiliation{
  \institution{University of Southampton}
  \city{Southampton}
  \country{UK}}
\email{ym7u22@soton.ac.uk}

\author{George Konstantinidis}
\affiliation{
  \institution{University of Southampton}
  \city{Southampton}
  \country{UK}}
\email{g.konstantinidis@soton.ac.uk}

\begin{abstract}
LLM-based multi-agent systems rely on agents and collaboration protocols, but their performance frequently deteriorates during deployment. When failures happen, whether an agent lacks resources, a protocol executes incorrectly, or a handoff fails, locating the root cause is difficult because different faults can produce the same failed outcomes. To solve this problem, we propose a Bayesian framework for diagnosing persistent faults by comparing reference and audit task executions. Instead of only looking at final team outcomes, our approach uses multiple evidence sources: verified member answers, execution conformance, and delivery records. A joint model separates reference reliability from new deterioration at the agent, protocol, and compatibility levels, accounting for the uncertainty in both. The framework combines these estimated performance drops with scope checks and duplicate-signal controls to assign a fault-level diagnosis, and abstains when evidence is insufficient. Experiments with controlled faults in code generation and mathematical reasoning show that our framework achieves higher fault-level accuracy and fewer off-scope alerts than an evidence-matched statistical detector and two LLM-as-a-judge evaluators.
\end{abstract}


\newcommand{\BibTeX}{\rm B\kern-.05em{\sc i\kern-.025em b}\kern-.08em\TeX}

\begin{document}

%%% The following commands remove the headers in your paper. For final 
%%% papers, these will be inserted during the pagination process.

%\pagestyle{fancy}
%\fancyhead{}

%%% The next command prints the information defined in the preamble.

\maketitle

%%%%%%%%%%%%%%%%%%%%%%%%%%%%%%%%%%%%%%%%%%%%%%%%%%%%%%%%%%%%%%%%%%%%%%%%
\section{Introduction}
\label{sec:introduction}

While Large Language Model (LLM)-based multi-agent systems (MASs) have demonstrated remarkable capabilities in complex problem-solving, their collaborative performance is fragile~\cite{tran2025multi}. These systems rely on intricate \emph{collaboration protocols} that orchestrate how agents plan, exchange proposals, review intermediate answers, and synthesize contributions~\cite{wu2023autogen,hong2024metagpt}. Although structured interactions such as multi-agent debate can enhance reasoning~\cite{du2024debate}, their efficacy is contingent upon model capabilities, coordination structures, and task characteristics~\cite{kim2026outgrow}. Collaborative success depends not only on the accuracy of individual agents but also on the robustness of their information exchange and verification. 

The reliability of LLM-based MASs can break down at multiple junctures.
Failures involving coordination, information loss, and faulty verification have been documented across various MAS frameworks~\cite{cemri2026multi}.
For instance, a reduced generation budget may truncate an agent's response, a flawed protocol may skip a critical review step, or an incompatible message format might prevent downstream agents from utilizing a valid contribution.
While existing strategies often attempt to recover from these isolated execution errors, diagnosing sustained deterioration relative to previously observed behavior provides a more effective foundation for maintaining robust collaborative performance.

Mitigating such deterioration requires precise localization, yet na\"\i ve diagnoses often lead to \emph{false blame} by attributing failures to fault-free agents when the actual cause is a defective coordination protocol or an incompatible handoff.
For example, if an agent's contribution consistently disappears before the final decision, the root cause could be an invalid generation, a stringent protocol filter, or an interface rejection.
These distinct mechanisms produce indistinguishable task-level outcomes but demand entirely different interventions.
A robust diagnostic framework must therefore disambiguate the fault level (agent, protocol, or compatibility) and its operational scope.

Existing diagnostic efforts typically fall into two categories, both of which are insufficient for identifying persistent collaborative deterioration. First, trust and reputation models evaluate past interactions to estimate an agent's expected behavior~\cite{huynh2006fire,teacy2006travos}. Assessing a reference reputation differs fundamentally from diagnosing a newly developed fault; an agent with modest but stable performance is not necessarily faulty, whereas a previously superior agent might silently deteriorate while still outperforming its peers. Second, trace-based attribution methods excel at localizing the responsible agent or erroneous step within a \emph{single} failed execution~\cite{zhang2025whowhen,zhang2025agentracer}. These methods do not establish whether a system component has suffered a persistent reliability drop across multiple executions. 

To address this gap, we formulate the problem of \emph{multi-level diagnosis of persistent faults} in LLM-based MASs. Our approach compares behavioral evidence across earlier reference executions and subsequent audit executions. For each team-protocol \emph{configuration}, the framework yields a diagnostic attribution at the agent-level (A), protocol-level (P), or compatibility-level (X). It incorporates an abstention state (U) when evidence is insufficient, distinguishing true diagnostic uncertainty from verified systemic health.

We propose a Bayesian inference framework that decouples reference reliability from subsequent component-level deterioration. By jointly estimating reference effects and state changes using evidence from task outcomes, execution traces, member contributions, and delivery records, our framework quantifies uncertainty across the entire execution history. We use shrinkage priors to encode the assumption that most system components remain stable while permitting sparse, substantial changes~\cite{piironen2017sparsity}. 
A decision rule then combines the posterior evidence scores with rule-based safeguards on execution records to assign a final fault-level diagnosis.
In summary, our main contributions are:
\begin{itemize}
    \item \textbf{Problem Formulation:} We formalize the configuration-level diagnosis of persistent agent, protocol, and compatibility faults in LLM-MASs, distinguishing between reference reputation, localized deterioration, and fault scope.
    \item \textbf{Multi-level Fault Diagnostic Framework:} We develop a robust Bayesian inference framework that integrates multiple evidence sources with a principled decision rule. This framework controls for evidence eligibility, handles diagnostic uncertainty (allowing for justified abstention), and separates fault diagnosis from reference reputation estimation.
    \item \textbf{Empirical Evaluation:} Through extensive evaluations on controlled single-fault mechanisms in code generation and mathematical reasoning, our framework demonstrates superior fault-level accuracy and fewer off-scope alerts compared to an evidence-matched baseline detector and two LLM-as-a-judge evaluators. Comprehensive ablations and sensitivity analyses further validate its resilience across diverse system configurations.
\end{itemize}
%%%%%%%%%%%%%%%%%%%%%%%%%%%%%%%%%%%%%%%%%%%%%%%%%%%%%%%%%%%%%%%%%%%%%%%%

\section{Related Work}
\label{sec:related_work}

This section reviews research on LLM-based multi-agent systems, transitioning from collaboration design to reliability analysis.
We then connect these domains with reputation modeling to position our framework for diagnosing persistent faults.

\textit{Multi-agent collaboration and organization.}
Distributing tasks among specialized agents requires robust coordination mechanisms.
Frameworks like AutoGen~\cite{wu2023autogen} program explicit message exchanges and tool use, while MetaGPT and ChatDev~\cite{hong2024metagpt,qian2024chatdev} structure workflows through role-based handoffs.
Alternatively, multi-agent debate refines solutions through iterative critique~\cite{du2024debate,liang2024debate}.
Although these approaches clarify collaboration structures, system success remains highly dependent on both individual model capabilities and collective answer selection~\cite{kim2026outgrow,maryanskyy2026selection,chen2026organizational}.
Consequently, task success is a property of the combined system, not merely a direct measure of individual reliability.
A decline in overall performance therefore cannot independently distinguish an unreliable agent from a flawed protocol or a compatibility mismatch.

\textit{Workflow and architecture optimization.}
Given the impact of coordination on LLM-MAS performance, recent research automates the search for optimal workflows.
Methods range from optimizing prompts and graph connectivity~\cite{zhuge2024gptswarm} to searching code-based workflows~\cite{zhang2025aflow,hu2025adas} and selecting query-dependent architectures~\cite{zhang2025maas}.
However, the primary objective of these approaches is to discover a superior design, not to diagnose faults in an existing system.
A new architecture might improve performance, but its success does not identify which original components degraded.
Our diagnostic objective complements these optimization efforts by focusing on fault attribution rather than searching for replacement workflows.

\textit{Failure analysis and attribution.}
Beyond design optimization, failure analysis investigates what goes wrong during execution.
Research in this area spans failure taxonomies~\cite{cemri2026multi,kuhn2010interaction}, trace-attribution methods for locating responsible agents and error steps~\cite{zhang2025whowhen,zhang2025agentracer}, fault-injection robustness studies~\cite{jia2026masfire}, and auditable behavior reconstruction~\cite{nian2026auditable}.
While these methods provide valuable evidence for debugging single executions, an isolated execution error does not necessarily indicate a persistent decline in reliability.
Our work shifts the focus from explaining individual failed traces to assessing sustained deterioration relative to earlier executions, distinguishing faults at the agent, protocol, and compatibility levels.

\textit{Trust and reputation modeling.}
Diagnosing persistent faults requires a reference of previous performance.
Trust and reputation models estimate future reliability using interaction histories, employing techniques like source integration, report discounting, and hierarchical evidence sharing to handle noisy data~\cite{huynh2006fire,teacy2006travos,teacy2012habit}.
Dynamic trust models, such as CogTrust~\cite{wang2026cogtrust}, further adapt to changing behavior over time.
However, a general trust assessment answers a fundamentally different question than a fault-level diagnosis.
A low trust score may simply reflect consistently weak performance, and a score decrease does not isolate whether the agent, the protocol, or their interaction is to blame.
Our framework utilizes reference reputation explicitly to make this comparison and isolate the fault level, separating diagnostic localization from broader questions of cooperative responsibility~\cite{deshmukh2026triad}.

%%%%%%%%%%%%%%%%%%%%%%%%%%%%%%%%%%%%%%%%%%%%%%%%%%%%%%%%%%%%%%%%%%%%%%%%
\section{Multi-Level Fault Diagnosis}
\label{sec:model}

\begin{figure*}
    \centering
    \includegraphics[width=0.7\linewidth]{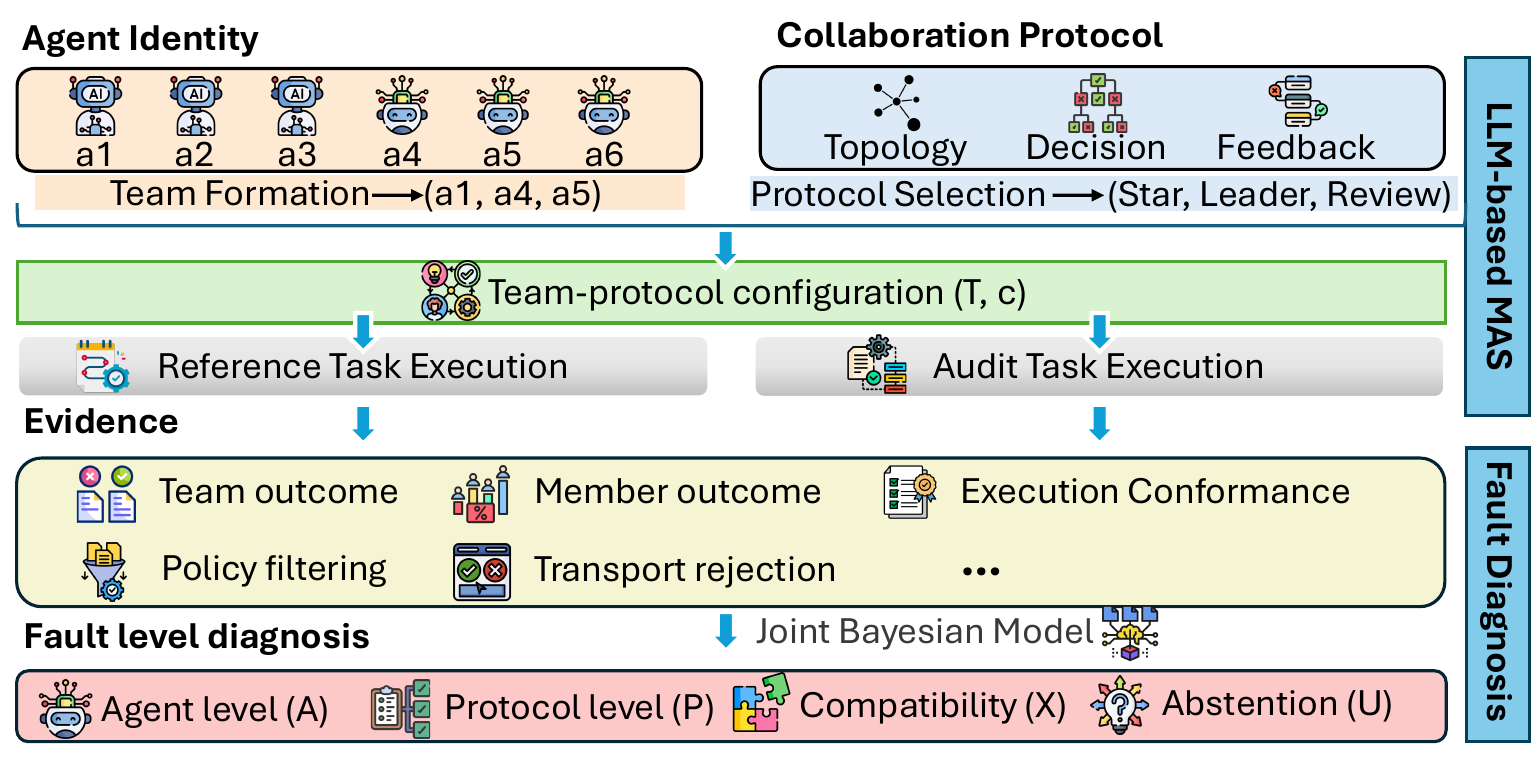}
    \caption{Multi-level fault diagnosis framework for LLM-based Multi-agent systems.}
    \label{fig:framework}
\end{figure*}

This section presents our framework for multi-level fault diagnosis (Fig.~\ref{fig:framework}).
We first formalize the diagnostic problem for team--protocol configurations using reference and audit executions (Sec.~\ref{subsec:formulation}).
We then introduce a joint Bayesian model that combines team outcomes, verified member answers, and execution records to estimate reference reliability and subsequent changes (Sec.~\ref{subsec:joint_model}).
Finally, Sec.~\ref{subsec:decision} describes how evidence safeguards and a decision rule translate these estimates into configuration-level diagnoses.

\subsection{Diagnostic Task}
\label{subsec:formulation}
We consider $M$ agents $a_1,\ldots,a_M$ that perform tasks under $L$ collaboration protocols $c_1,\ldots,c_L$.
An agent identity refers to its nominal model, prompt, tools, supporting code, memory policy, and decoding settings.
A protocol specifies how agents request, exchange, review, and combine contributions.
We reserve $c_0$ for solo execution by a one-member team.
A collaborative \emph{configuration} $(T,c)$ pairs a team $T$ with a protocol $c\ne c_0$.
In task execution $e$, a team $T_e\subseteq\{1,\ldots,M\}$ performs task $x_e$ under protocol $c_e$, and a verifier supplies the \emph{team outcome}: $Y_e=1$ for success or $Y_e=0$ for failure.
Here $i\in T_e$ means that agent $a_i$ is a member of the team.

Diagnosis relies on comparing two sets of task executions: \emph{reference executions} $\mathcal R$, which establish reference behavior, and \emph{audit executions} $\mathcal W$, whose behavior is assessed relative to that reference.
% The comparison retains the same nominal agent identities and covers comparable tasks and protocols.
The comparison retains the same nominal agent and protocol identities and uses the same tasks across reference and audit executions.
The two sets contain distinct executions even when the same tasks recur.
Available evidence comprises team outcomes, verified member answers, and execution records.
For each collaborative configuration, we seek to diagnose fault in an agent across its uses (A), a protocol (P), or an agent's compatibility with a particular protocol (X), or to abstain (U) when diagnostic evidence is insufficient.
We consider a single fault mechanism that, when present, remains active across repeated audit executions.
The fault \emph{level} concerns which component has deteriorated, whereas its \emph{scope} comprises the configurations affected.
A protocol fault need not affect every team using that protocol: an incorrect filtering policy may exclude one agent's contributions and therefore affect only teams containing that agent under the protocol.

\subsection{Estimating Reference Behavior and Change}
\label{subsec:joint_model}
We combine team outcomes, verified member answers, and execution records in a joint Bayesian model to estimate reference reputation and component changes, together with uncertainty in these estimates.
We refer to recorded outcomes and execution measurements as \emph{observations}; these observations and the accompanying records provide \emph{evidence} for diagnosis.
The model is fitted separately within each task domain using reference and audit observations.

\noindent
\textbf{Reference reputation.}
To determine what has changed, we first need a reference for the system's behavior in the reference executions.
We define a reference predictor that combines task, agent, protocol, and compatibility effects.
\begin{equation}
\eta_e^0=\beta+\delta_{x_e}+\gamma_{c_e}
 +\frac{1}{|T_e|}\sum_{i\in T_e}(\theta_i+\omega_{i,c_e}).
\label{eq:marginal_model}
\end{equation}
Here $\beta$ is the overall intercept, $\delta_x$ is a task effect, $\theta_i$ is an agent effect, and $\gamma_c$ is a protocol effect.
The compatibility effect $\omega_{i,c}$ describes how agent $i$ performs under protocol $c$ beyond their separate effects: a generally capable agent may still work poorly under a particular protocol.
These agent, protocol, and compatibility reference effects describe reference reliability; their posterior distributions constitute \emph{reference reputation}.
Averaging agent and compatibility effects avoids a mechanical increase with team size.
Interactions between agents are outside this specification.

For solo execution, protocol and compatibility effects are fixed at $\gamma_{c_0}=\omega_{i,c_0}=0$.
Solo reference executions therefore provide evidence about agent effects without protocol or compatibility contributions.
Agent and compatibility reference effects satisfy zero-sum constraints.
\begin{equation}
\small
\sum_{i=1}^M\theta_i=0,\qquad
\sum_{i=1}^M\omega_{i,c}=0\quad(c\ne c_0).
\label{eq:compat_constraint}
\end{equation}
% Thus agent reference effects are relative to the agents considered, while the compatibility effects for each protocol sum to zero.
These constraints remove common shifts between the intercept and agent effects, and between protocol and compatibility effects.
Comparing sufficiently varied teams under each protocol then helps distinguish protocol-wide effects from member-specific compatibility effects.
A negative reference effect describes a disadvantage, not evidence of a newly introduced fault.

\noindent
\textbf{Changes in team outcomes.}
To distinguish pre-existing differences from new fault, we fit reference and audit observations jointly.
\begin{equation}
\small
\begin{aligned}
Y_e&\sim\operatorname{Bernoulli}(\sigma(\eta_e)),\\
\eta_e&=\eta_e^0+w_e\Bigl[\Delta\beta+\Delta\delta_{x_e}
 +\rho_{c_e}+\Delta\gamma_{c_e}
 +\frac{1}{|T_e|}\sum_{i\in T_e}
 (\Delta\theta_i+\Delta\omega_{i,c_e})\Bigr].
\end{aligned}
\label{eq:change_model}
\end{equation}
Here $\sigma(t)=(1+\exp(-t))^{-1}$ maps the predictor to a success probability, so the effects are on the log-odds scale.
The audit indicator $w_e$ is zero for a reference execution and one for an audit execution.
The parameters $\Delta\theta_i$, $\Delta\gamma_c$, and $\Delta\omega_{i,c}$ describe agent, protocol, and compatibility changes in team outcomes, with negative values indicating deterioration.
Global, task-specific, and protocol-specific variation between reference and audit executions is represented by $\Delta\beta$, $\Delta\delta_x$, and $\rho_c$.
These terms accommodate shifts that are not directly scored as component faults, unlike the diagnostic changes above.
Their separation from component changes depends on the model and its priors, as discussed in Appendix~\ref{app:model_identifiability}.
For solo execution, protocol change, compatibility change, and protocol-specific variation remain zero.
Unlike agent and compatibility reference effects, their changes are not constrained to sum to zero.
One agent's deterioration need not imply another's improvement.

\noindent
\textbf{Evidence from member answers.}
Team outcomes alone can hide agent faults when teammates compensate.
An agent may produce an initial answer and later revise it during collaboration.
We verify its first eligible answer to assess the member's contribution before later revisions, retaining at most one member outcome per task execution.
The resulting \emph{member outcome} $Y^{\mathrm m}_{e,i}$ is one for success and zero for failure.
If no eligible answer step is recorded, or verification is unresolved, no member outcome enters the model; Appendix~\ref{app:model_measurements} specifies the extraction rules.
If missingness depends on the unobserved outcomes, omitting these observations can bias inference.

An individual answer and the team's final answer can have different reference performance because collaboration may correct or combine contributions.
We therefore give member outcomes their own reference effects.
\begin{equation}
\small
\begin{aligned}
Y^{\mathrm m}_{e,i}&\sim\operatorname{Bernoulli}(\sigma(\eta^{\mathrm m}_{e,i})),\\
\eta^{\mathrm m}_{e,i}&=\beta^{\mathrm m}+\delta^{\mathrm m}_{x_e}
 +\theta^{\mathrm m}_i+\phi^{\mathrm m}_{c_e}
 +w_e(\Delta\beta^{\mathrm m}+\Delta\theta_i).
\end{aligned}
\label{eq:member_block}
\end{equation}
The superscript $\mathrm m$ distinguishes member-outcome parameters from those for team outcomes, and $\Delta\beta^{\mathrm m}$ allows their overall reference--audit shifts to differ.
Only the agent-change parameter $\Delta\theta_i$ is shared, allowing verified member answers to inform agent deterioration in the team-outcome model.
This link assumes that the same underlying agent change contributes to both kinds of outcome across protocols.
The assumption can fail if interactions before the first eligible answer already alter that answer.

\noindent
\textbf{Evidence from execution records.}
Execution records reveal how collaboration proceeded, beyond whether the final answer succeeded.
We first examine \emph{execution conformance}, shortened to conformance: whether recorded steps and contribution context follow the protocol's reference execution pattern.
For example, an expected review stage may be absent even when the team still produces an answer.
The conformance indicator $K_e$ is one when the reference step-count pattern and any required contribution-context checks are satisfied.
\begin{equation}
\small
K_e\sim\operatorname{Bernoulli}\!\left(
 \sigma\left(k_{c_e}+w_e\Bigl[u_{c_e}
 +\sum_{i\in T_e}v_{i,c_e}\Bigr]\right)\right).
\label{eq:conformance_block}
\end{equation}
The predictor combines the reference effect $k_c$ with a protocol-wide change $u_c$ and changes $v_{i,c}$ associated with the participating members.
These member-specific changes are summed rather than averaged as in the team-outcome model.
Conformance measures recorded execution structure and context, not the correctness of reasoning or answers.

Conformance alone does not establish why a contribution is absent.
Delivery records distinguish a protocol policy excluding a contribution (\emph{policy filtering}) from an agent--protocol interface rejecting it during delivery (\emph{transport rejection}).
For a valid record, $F_e=1$ means no policy filtering was recorded and $J_e=1$ means no transport rejection was recorded.
\begin{equation}
\small
\begin{aligned}
F_e&\sim\operatorname{Bernoulli}
 \bigl(\sigma(f_{c_e}+w_e d_{c_e})\bigr),\quad
J_e\sim\operatorname{Bernoulli}\!\left(
 \sigma\left(j_{c_e}+w_e\sum_{i\in T_e}r_{i,c_e}\right)\right).
\end{aligned}
\label{eq:delivery_blocks}
\end{equation}
Relative to reference effects $f_c$ and $j_c$, $d_c$ represents a protocol-wide filtering change, whereas $r_{i,c}$ represents a transport change associated with member $i$ under protocol $c$.
Negative changes indicate more frequent recorded filtering or rejection, respectively.
These records describe how contributions were handled, not whether excluding or rejecting them harmed the team.
Recorded member identities are retained for the evidence checks in Section~\ref{subsec:decision}.
Appendix~\ref{app:model_measurements} defines the measurements and the records retained for analysis.

\noindent
\textbf{Joint estimation.}
Each of the five observation models contributes a likelihood that assigns probabilities to its recorded measurements.
We combine the five observation models by assuming conditional independence among the observations given the model parameters. 
Priors describe assumptions about the parameters before observing the data.
Reference effects receive Gaussian priors, with hierarchical scales where specified, allowing differences across tasks and components without assuming that only a few reference effects are nonzero.
The variation parameters $\Delta\beta$, $\Delta\delta_x$, $\rho_c$, and $\Delta\beta^{\mathrm m}$ receive zero-centered Gaussian priors that constrain their magnitude while allowing shifts in either direction.
For diagnostic changes, we instead favor a sparse pattern in which most changes remain near zero and relatively few are substantial.
We express this preference through regularized horseshoe \emph{change priors}~\cite{piironen2017sparsity}.
These priors apply \emph{shrinkage}, pulling weakly supported changes toward zero while allowing larger changes when the evidence supports them.
Regularization also constrains very large changes whose magnitudes are weakly determined by the observations.

% Compatibility changes $\Delta\omega_{i,c}$ and member-specific conformance changes $v_{i,c}$ each share shrinkage strength within an agent across protocols, with separate groups for the two types of change.
% For these changes, separate agent groups limit the direct effect of one agent's large changes on the regularization of other agents.
% Each remaining type of diagnostic change shares shrinkage strength across all its parameters.
% Parameters within a group retain their own values and need not have the same sign or magnitude.
% Appendix~\ref{app:model_priors} specifies the distributions, parameter groups, and posterior computation.

We use grouped shrinkage to allow shrinkage strength to vary across different types of diagnostic change.
For compatibility changes $\Delta\omega_{i,c}$ and member-specific conformance changes $v_{i,c}$, parameters are additionally grouped by agent across protocols, with separate groups for the two change types.
This shares information about change magnitudes within an agent while limiting the direct influence of one agent's large changes on shrinkage for other agents.
Each remaining type of diagnostic change forms a single group containing all its parameters.
Parameters within a group share group-level shrinkage strength, not their values, and may differ in sign and magnitude.
Appendix~\ref{app:model_priors} provides the full prior specification and posterior computation.

Combining the priors with the observation likelihoods defines a joint posterior distribution over the model parameters.
We approximate this posterior by sampling, carrying uncertainty in reference reputation into subsequent diagnosis.

\subsection{From Change Evidence to Diagnosis}
\label{subsec:decision}

The fitted model estimates changes; the decision rule determines which fault level, if any, these changes support for each collaborative configuration.
We first quantify support for deterioration, then apply safeguards before selecting a diagnosis or abstaining.
Table~\ref{tab:model_channels} links the observed evidence to the change parameters used for each fault level.

\begin{table}[t]
\centering\small
\setlength{\tabcolsep}{3pt}
\caption{Change parameters used to compute evidence scores for each fault level. Dashes indicate zero scores.}
\label{tab:model_channels}
\begin{tabular}{@{}lccc@{}}
\toprule
Evidence & \shortstack{A} & \shortstack{P} & \shortstack{X} \\
\midrule
\shortstack[l]{Team and member outcomes ($o$)} & $\Delta\theta_i$ & $\Delta\gamma_c$ & $\Delta\omega_{i,c}$ \\
Execution conformance ($k$) & -- & $u_c$ & $v_{i,c}$ \\
Policy filtering ($f$) & -- & $d_c$ & -- \\
Transport rejection ($j$) & -- & -- & $r_{i,c}$ \\
\bottomrule
\end{tabular}
\end{table}

\noindent
\textbf{Computing evidence scores.}
An \emph{evidence score} is the posterior probability that deterioration exceeds a \emph{practical-change threshold} $\kappa>0$.
We write this score as $q_z^h(T,c)$, where $z\in\{A,P,X\}$ is the fault level and $h\in\{o,k,f,j\}$ indexes the evidence rows in Table~\ref{tab:model_channels}.
For outcomes, the scores are
\begin{equation}
\small
\begin{aligned}
q_A^o(T,c)&=\Pr\!\left(\frac{1}{|T|}\sum_{i\in T}[-\Delta\theta_i]_+>\kappa\mid\mathcal E\right),\\
q_P^o(T,c)&=\Pr\bigl([-\Delta\gamma_c]_+>\kappa\mid\mathcal E\bigr),\\
q_X^o(T,c)&=\Pr\!\left(\frac{1}{|T|}\sum_{i\in T}[-\Delta\omega_{i,c}]_+>\kappa\mid\mathcal E\right).
\end{aligned}
\label{eq:exceedance}
\end{equation}
Here $[t]_+=\max(t,0)$ retains deterioration but not improvement, and $\mathcal E$ contains the reference and audit observations used in fitting.
Taking negative parts before averaging keeps one member's improvement from cancelling another's deterioration.
Verified member answers inform $q_A^o$ through the shared agent change $\Delta\theta_i$, rather than supplying a separate score.
Conformance and delivery scores use the same scalar or team-average construction with the parameters in Table~\ref{tab:model_channels}; Appendix~\ref{app:model_decision} gives their formulas.
The \emph{decision threshold} $\pi_{\min}\in(0,1)$ determines whether an evidence score is sufficient to support a diagnosis.
Thus $\kappa$ concerns deterioration magnitude, whereas $\pi_{\min}$ concerns the probability that this magnitude is exceeded.

\noindent
\textbf{Checking policy filtering and limiting duplicate signals.}
A protocol's filtering policy may appropriately exclude answers from a deteriorated member.
The same filtering can also affect team outcomes and conformance, creating signals that need not indicate a separate compatibility fault.
We therefore apply three \emph{evidence safeguards} before combining the scores.

First, a member is eligible to support policy-filtering evidence only if it is recorded as filtered in the audit configuration, passes filtering-rate checks, and has an \emph{individual-agent evidence score} below the decision threshold.
This score assesses the member's own deterioration rather than deterioration averaged over the team.
Without an eligible member, the policy-filtering evidence score is set to zero; other protocol scores are unchanged.
An individual-agent score below the decision threshold does not establish stability.

Second, when the retained policy-filtering score reaches the decision threshold but the transport-rejection score does not, we reassess compatibility using members outside the eligible set.
The larger of their outcome and conformance compatibility scores caps both existing scores.
This adjustment limits repeated attribution of member-specific effects of policy filtering to a compatibility fault.

Third, we recompute the conformance-based compatibility evidence score excluding members whose individual-agent evidence scores reach the decision threshold, and use it to cap the previous score.
This limits repeated attribution of agent deterioration to a compatibility fault.
Both recomputation safeguards apply only when some, but not all, members remain.

These evidence-score adjustments use the existing posterior samples, require no new task executions or refitting, and never increase a score or alter transport-rejection scores.
They do not correct bias from outcome-dependent missingness (Section~\ref{subsec:joint_model}).
Appendix~\ref{app:model_decision} defines the individual-agent score, filtering-rate checks, and exact subset calculations.

\noindent
\textbf{Selecting a diagnosis or abstaining.}
Let $\widetilde q_z^h$ denote the \emph{adjusted evidence scores}.
For each fault level, the \emph{level score} is $s_z(T,c)=\max_h\widetilde q_z^h(T,c)$.
The level $z_{\max}$ with the largest level score determines the decision.
\begin{equation}
\widehat z(T,c)=
\begin{cases}
z_{\max},&s_{z_{\max}}(T,c)\geq\pi_{\min},\\
U,&\text{otherwise}
\end{cases}.
\label{eq:selective_diagnosis}
\end{equation}
Level scores need not sum to one and are not probabilities that a level is the true cause.
Several high level scores do not themselves trigger abstention.
The framework abstains (U) only when every level score is below the decision threshold.

%%%%%%%%%%%%%%%%%%%%%%%%%%%%%%%%%%%%%%%%%%%%%%%%%%%%%%%%%%%%%%%%%%%%%%%%
\providecommand{\experimentfigdir}{figures}
\providecommand{\acap}{\textsc{a-cap}}
\providecommand{\pfilter}{\textsc{p-filter}}
\providecommand{\pstep}{\textsc{p-step}}
\providecommand{\xrecord}{\textsc{x-record}}
\providecommand{\xnorecord}{\textsc{x-no-record}}

\section{Experiments}
\label{sec:experiments}
This section evaluates our proposed framework's performance in identifying the level of persistent faults and preventing false blame outside the fault's scope.
Experiments in code generation and mathematical reasoning assess diagnostic accuracy, robustness to changes in fault strength and target agent, and the contributions of individual evidence sources and modeling components.
Code and experimental results are available online\footnote{\url{https://anonymous.4open.science/r/llm-mas-fault-diagnosis-D9E2}}.

\subsection{Experimental Setup}
\label{subsec:setup}
We evaluate fault-level diagnosis through controlled reference and audit executions of coding and mathematics tasks, using a common agent roster, team compositions, and collaboration protocols.

\noindent
\textbf{Tasks and systems.}
We use 22 LiveCodeBench tasks for code generation~\cite{jain2024livecodebench}, alongside 11 MATH~\cite{hendrycks2021math} and 11 Omni-MATH~\cite{gao2024omnimath} tasks for mathematics.
Six agents combine Qwen3-32B~\cite{qwen2025qwen3} and Llama-3.3-70B-Instruct~\cite{meta2024llama33} with instructions for direct answering, planning, or verification.
We screened candidate tasks by running these agents individually and retained tasks with an overall success rate of 20--80\% across their screening executions.
This excludes tasks that the agent roster almost always solves or fails.
Screening executions are excluded from diagnostic fitting, and the selected tasks are not used to tune the framework.
The agents form ten three-agent teams in a balanced $2$-$(6,3,2)$ design: each agent appears in five teams, and each pair appears in two teams.
Every team uses all six protocols in Table~\ref{tab:protocols}.
This design balances agent and pair coverage and provides overlapping team compositions for comparing protocol-wide and agent-specific compatibility effects.

\begin{table}[!t]
\centering\small
\setlength{\tabcolsep}{3pt}
\caption{Collaboration protocols.}
\label{tab:protocols}
\resizebox{0.9\columnwidth}{!}{%
\begin{tabular*}{\columnwidth}{@{\extracolsep{\fill}}llll@{}}
\toprule
ID & Topology & Decision & Feedback \\
\midrule
$P_1$ & Independent & Majority & None \\
$P_2$ & Star & Leader & One-pass review and revision \\
$P_3$ & Complete & Majority & Review and revision (2 rounds) \\
$P_4$ & Complete & Adjudicator & One-pass critique (2 rounds) \\
$P_5$ & Chain & Leader & Review and revision \\
$P_6$ & Chain & Majority & None \\
\bottomrule
\end{tabular*}}
\end{table}

\noindent
\textbf{Execution design and faults.}
For the five-fault evaluation, each domain uses one shared set of reference executions across all audit conditions.
The audits include one fault-free condition, used to check whether a method reports a fault when none was injected, and five conditions with one persistent fault mechanism each.
Reference and audit executions cover the same 22 tasks, all 60 collaborative configurations, and the six agents acting alone.
Each task is executed three times per configuration or solo agent to capture variation in generated answers.
Solo executions in both reference and audit conditions provide evidence of agent performance and deterioration without collaboration.
Both solo and collaborative executions can fail a task even when no fault is injected.

We use controlled interventions to model failures arising from constrained generation budgets, incorrect coordination logic, and failed message handoffs.
These mechanisms affect different components, providing distinct tests of agent-, protocol-, and compatibility-level diagnosis.
\acap{} sharply reduces one agent's per-call output budget across solo and collaborative executions.
\pfilter{} makes P4 filter selected members' contributions, while \pstep{} omits its critique step.
\xrecord{} introduces a handoff rejection with an explicit record, whereas \xnorecord{} introduces a parsing failure without an explicit rejection record.
Under a fault-injected condition, a configuration is \emph{exposed} if the intervention applies to it and \emph{unexposed} otherwise, regardless of whether its task executions succeed or fail.
Separate manipulation checks confirm measurable deterioration under each of the five faults (Appendix~\ref{app:manipulation}).
Any A/P/X diagnosis on an unexposed configuration or under the fault-free condition is counted as a \emph{false alert}.
We also assess robustness to a less restrictive output cap and a different parsing-fault target, using fresh task-matched reference and audit executions with unchanged framework settings.
Appendix~\ref{app:experimental_setup} specifies the generation budgets, fault targets, and execution design.

\begin{table}[!t]
\centering\small
\setlength{\tabcolsep}{3pt}
\caption{Diagnostic metrics.}
\label{tab:metrics}
\resizebox{0.9\columnwidth}{!}{%
\begin{tabular*}{\columnwidth}{@{\extracolsep{\fill}}lcc@{}}
\toprule
Metric & Definition & Preferred \\
\midrule
Fault-level accuracy & $C/N$ & Higher \\
Wrong-level rate & $W/N$ & Lower \\
Abstention rate & $U/N$ & Context-dependent \\
Off-scope alert rate & $F_{\rm out}/N_{\rm out}$ & Lower \\
Fault-free alert rate & $F_0/N_0$ & Lower \\
\bottomrule
\end{tabular*}}
\end{table}

\noindent
\textbf{Comparators.}
We compare the framework with a rule-based statistical detector and two LLM judges.
We construct the \emph{evidence-matched detector} (EMD) using the same team outcomes, verified member answers, execution conformance, and delivery records as our framework.
Instead of joint Bayesian estimation and posterior evidence scores, EMD compares pooled reference and audit rates using signed pooled two-proportion statistics~\cite{agresti2013categorical}.
It aggregates observations by agent, protocol, and agent--protocol pair, then applies eligibility checks and a fixed priority rule to select A, P, X, or U.
The comparison evaluates complete diagnostic procedures, which also differ in aggregation and evidence handling.

Motivated by LLM-based failure attribution from multi-agent execution traces~\cite{zhang2025whowhen}, we compare two LLM judges that assign fault-level diagnoses from different forms of evidence.
The \emph{evidence-window judge} (EWJ) assesses changes using reference--audit summaries and evidence across configurations.
The \emph{trace judge} (TJ) interprets individual failed executions without reference evidence, adapting trace-based attribution to our diagnosis task.
Both use GLM-4-32B-0414~\cite{glm2025glm4}, outside the agent roster, and aggregate their judgments into one A/P/X/U decision per configuration and audit condition.
All four methods are evaluated on the same configuration--condition pairs in the five-fault comparison.
The fault-strength and target-agent variations compare only our framework and EMD.
Appendix~\ref{app:experiments} specifies task verification, parameter choices, fitting, and comparator rules and inputs.

\noindent
\textbf{Metrics.}
We assess fault-level accuracy on exposed configurations and false alerts on unexposed and fault-free configurations using the metrics in Table~\ref{tab:metrics}.
All counts refer to configuration--condition pairs rather than individual task executions.
For exposed configurations, $N=C+W+U$ counts correct diagnoses, wrong-level diagnoses, and abstentions.
Let $N_{\rm out}$ count unexposed configurations under fault conditions and $N_0$ count configurations under the fault-free condition, with corresponding off-scope and fault-free alert counts $F_{\rm out}$ and $F_0$.
Macro accuracy weights the five fault conditions equally, whereas pooled accuracy weights exposed configurations equally.

\subsection{Diagnostic Performance}
\label{subsec:localization}

We first compare fault-level accuracy and false-alert rates across the five fault conditions, then assess robustness to changes in fault strength and target agent.

\noindent
\textbf{High fault-level accuracy on exposed configurations.}
Our proposed framework correctly diagnoses all 113 exposed configurations across both domains (Table~\ref{tab:main}).
Its macro fault-level accuracy exceeds that of EMD, the strongest comparator on this metric, by 26.7 percentage points in code and 34.7 percentage points in mathematics.

\begin{table}[!t]
\centering\small
\setlength{\tabcolsep}{3pt}
\caption{Fault-level accuracy on exposed configurations.}
\label{tab:main}
\resizebox{0.9\columnwidth}{!}{%
\begin{tabular}{@{}lrrrrrrrr@{}}
\toprule
 & \multicolumn{4}{c}{Code} & \multicolumn{4}{c}{Maths} \\
\cmidrule(lr){2-5}\cmidrule(lr){6-9}
Condition & Ours & EMD & EWJ & TJ & Ours & EMD & EWJ & TJ \\
\midrule
\acap & \textbf{30/30} & 20/30 & 0/30 & 10/30 & \textbf{30/30} & 8/30 & 7/30 & 10/30 \\
\pfilter & \textbf{5/5} & \textbf{5/5} & 0/5 & 2/5 & \textbf{8/8} & \textbf{8/8} & 0/8 & 5/8 \\
\pstep & \textbf{10/10} & \textbf{10/10} & 1/10 & 0/10 & \textbf{10/10} & \textbf{10/10} & 0/10 & 8/10 \\
\xrecord & \textbf{5/5} & \textbf{5/5} & 2/5 & 0/5 & \textbf{5/5} & \textbf{5/5} & 2/5 & 1/5 \\
\xnorecord & \textbf{5/5} & 0/5 & 2/5 & 0/5 & \textbf{5/5} & 0/5 & 4/5 & 1/5 \\
\midrule
\textit{Macro} & \textbf{1.000} & 0.733 & 0.180 & 0.147 & \textbf{1.000} & 0.653 & 0.287 & 0.432 \\
\textit{Pooled $C/N$} & 55/55 & 40/55 & 5/55 & 12/55 & 58/58 & 31/58 & 13/58 & 25/58 \\
\bottomrule
\end{tabular}}
\end{table}

The largest gains over EMD concern agent faults and compatibility faults without an explicit transport-rejection record.
Under \acap{}, our framework correctly diagnoses all 30 exposed configurations in each domain, while EMD correctly diagnoses 20 in code and 8 in mathematics.
Under \xnorecord{}, our framework correctly diagnoses all five exposed configurations in each domain, whereas EMD diagnoses none correctly.
These results show that an explicit transport-rejection record is not required in this setting: our framework can diagnose compatibility faults using the remaining team outcomes, verified member answers, and execution records.
For \pfilter{}, \pstep{}, and \xrecord{}, EMD matches our framework's fault-level accuracy on exposed configurations; these conditions provide explicit execution signals.

\begin{figure}[!t]
\centering
\includegraphics[width=0.49\columnwidth]{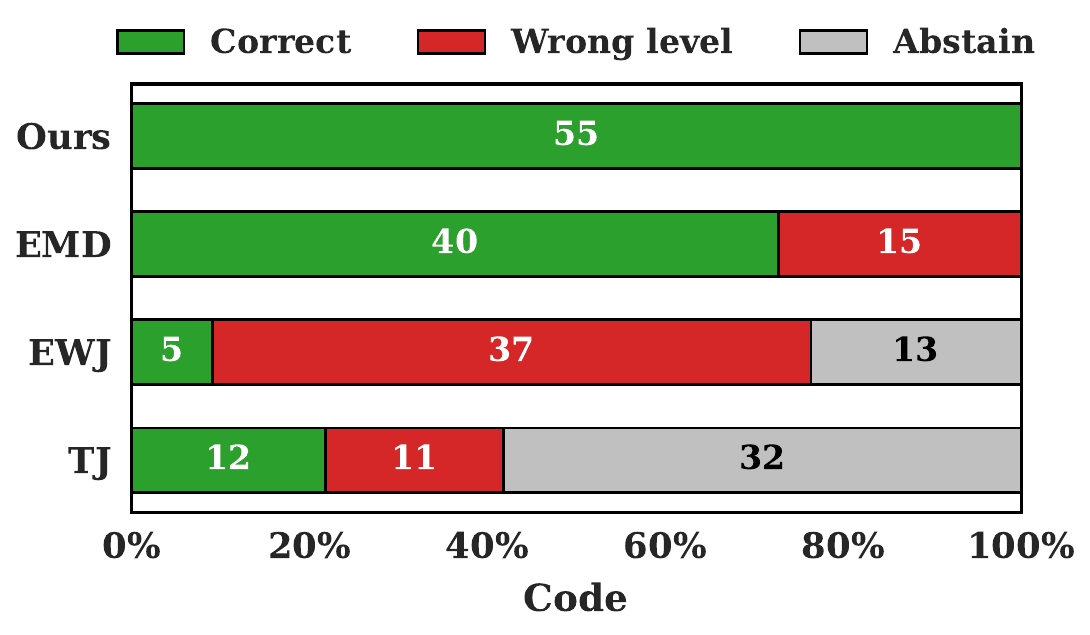}\hfill
\includegraphics[width=0.49\columnwidth]{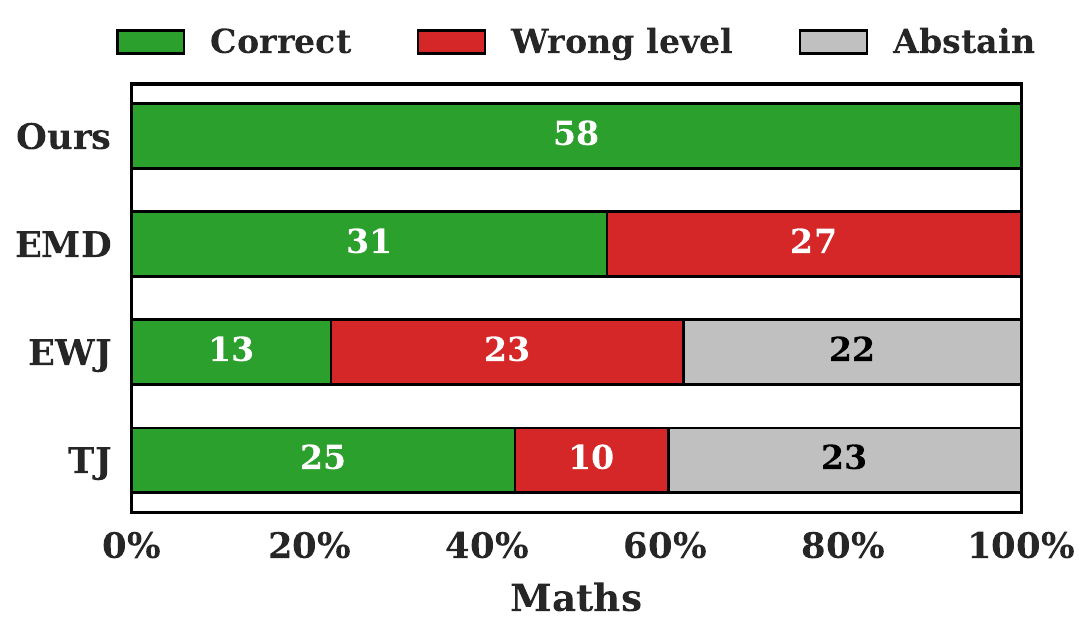}
\caption{Correct diagnoses, wrong-level diagnoses, and abstentions on exposed configurations.}
\label{fig:diagnostic_outcomes}
\end{figure}

Figure~\ref{fig:diagnostic_outcomes} distinguishes wrong-level diagnoses from abstentions.
EMD assigns a fault level to every exposed configuration but makes wrong-level diagnoses, whereas TJ frequently abstains and still makes wrong-level diagnoses.

\begin{figure}[!t]
\centering
\includegraphics[width=0.49\columnwidth]{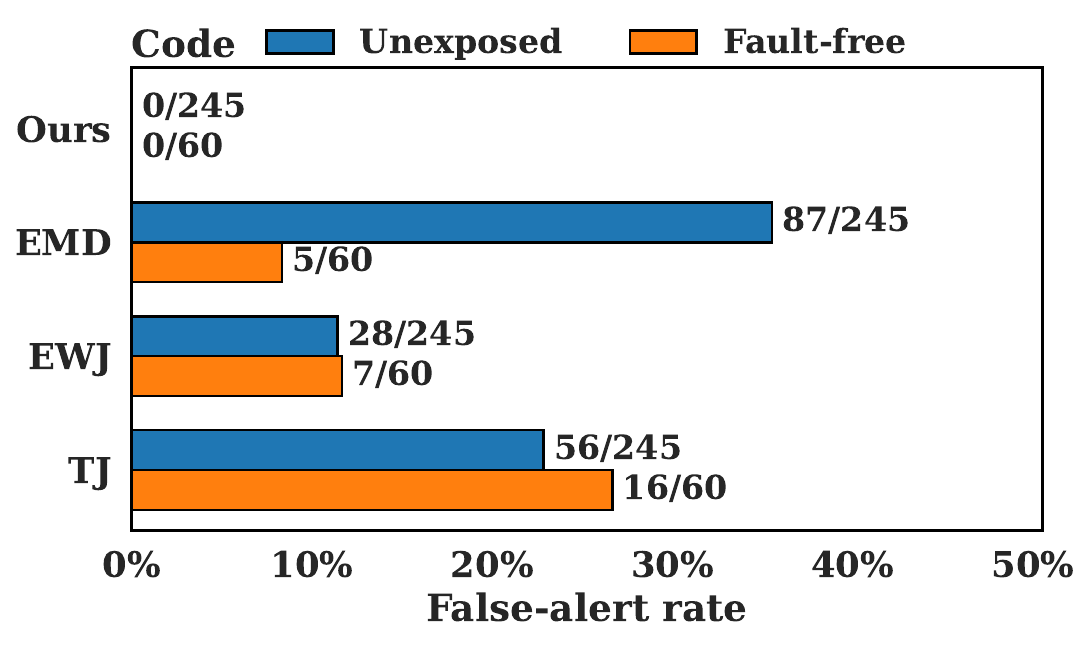}\hfill
\includegraphics[width=0.49\columnwidth]{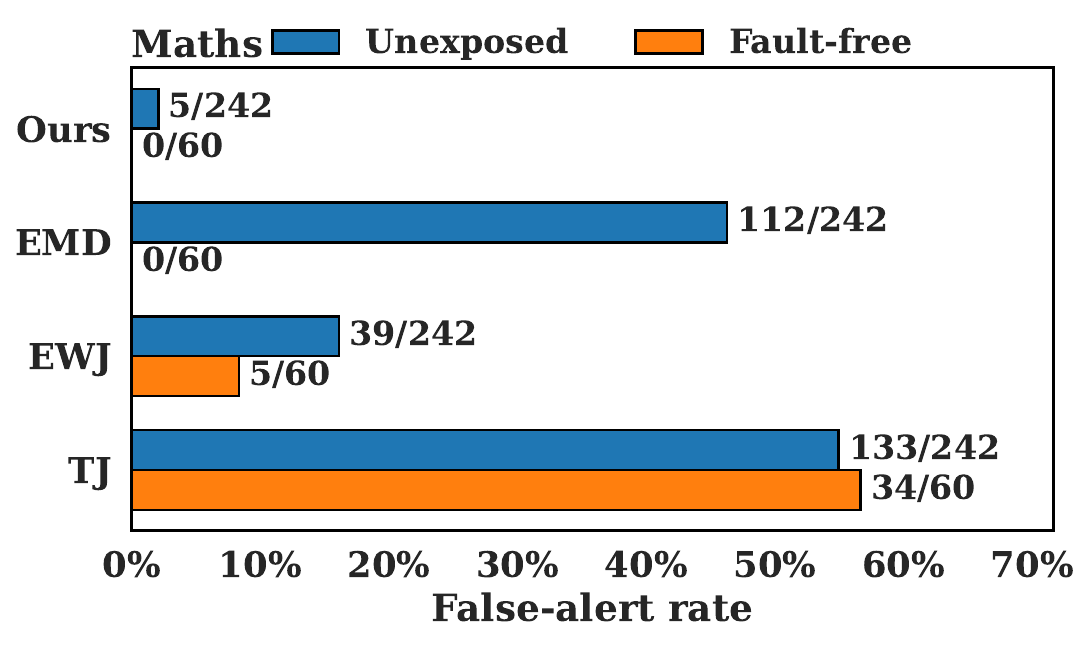}
\caption{Off-scope and fault-free alerts.}
\label{fig:false_alerts}
\end{figure}

\noindent
\textbf{Lower off-scope and fault-free alert rates.}
\label{subsec:falseblame}
Across both domains, our framework combines correct diagnoses on all exposed configurations with lower aggregate off-scope and fault-free alert rates than all three comparators (Figure~\ref{fig:false_alerts}).
It raises five off-scope alerts (1.0\%, 5/487) and no alerts on fault-free configurations (0/120); Table~\ref{tab:alerts} provides the complete counts.
Every fault-free configuration contains failed task executions, yet our framework raises no alerts, showing that these failures need not imply a persistent fault.

Our framework meets the predefined joint evaluation target in code; in mathematics, the only violation is five off-scope alerts under \xrecord{}.
These alerts cover all five unexposed P4 configurations.
The outcome-based protocol evidence score is shared across P4 configurations and exceeds the decision threshold.
Stronger compatibility evidence determines the correct X diagnoses for exposed configurations, whereas the unexposed configurations receive P diagnoses.
Section~\ref{subsec:robustness} relates these alerts to the prior-sensitive allocation of outcome changes among protocol, compatibility, and protocol-specific variation terms.

\noindent
\textbf{Accurate diagnosis under a less restrictive output cap.}
To assess robustness to a less restrictive resource constraint, we relax the output cap on the same target agent.
Member performance declines less than under the stricter cap in both domains, yet our framework correctly diagnoses all 30 exposed configurations in each domain with no off-scope alerts (Table~\ref{tab:strength_target}).
In mathematics, exposed-team success falls by 1.5 percentage points, compared with 16.5- and 16.7-point drops in the member's first-contribution and solo success rates.
This contrast illustrates the value of retaining member-level evidence when changes in team outcomes are small.
In code, the team-success decline remains approximately seven points, so the small team-outcome change is specific to mathematics in this comparison.

\noindent
\textbf{Correct compatibility diagnosis after changing the target agent.}
To assess robustness to target-agent variation, we apply the same P2 parsing fault to $a_5$ instead of $a_2$, changing the exposed configurations while holding the protocol and fault mechanism fixed.
Our framework correctly diagnoses all five exposed configurations in each domain with no off-scope alerts (Table~\ref{tab:strength_target}).
EMD assigns the wrong fault level to all five exposed configurations in each domain.

\begin{table}[!t]
\centering\small
\setlength{\tabcolsep}{3pt}
\caption{Fault-level accuracy and off-scope alerts under fault-strength and target-agent variation.}
\label{tab:strength_target}
\resizebox{0.65\columnwidth}{!}{%
\begin{tabular}{@{}llrrrr@{}}
\toprule
 & & \multicolumn{2}{c}{$C/N$} & \multicolumn{2}{c}{Off-scope} \\
\cmidrule(lr){3-4}\cmidrule(lr){5-6}
Domain & Condition & Ours & EMD & Ours & EMD \\
\midrule
Code & Cap 256 & \textbf{30/30} & 20/30 & \textbf{0/30} & 22/30 \\
 & P2 parsing, $a_5$ & \textbf{5/5} & 0/5 & \textbf{0/55} & 5/55 \\
Maths & Cap 256 & \textbf{30/30} & 20/30 & \textbf{0/30} & 5/30 \\
 & P2 parsing, $a_5$ & \textbf{5/5} & 0/5 & \textbf{0/55} & 30/55 \\
\bottomrule
\end{tabular}}
\end{table}

\subsection{Component Contributions}
\label{subsec:components}

We assess how execution conformance and delivery records contribute to fault-level diagnosis, and how agent-specific shrinkage groups and the policy-score gate affect off-scope alerts.
The ablations retain the same diagnostic target and thresholds.
Table~\ref{tab:ablation} reports their performance; Appendix~\ref{app:factorisation} defines the variants.

\begin{table*}[!t]
\centering\small
\setlength{\tabcolsep}{3pt}
\caption{Diagnostic performance by component.}
\label{tab:ablation}
\resizebox{\textwidth}{!}{%
\begin{tabular*}{\textwidth}{@{\extracolsep{\fill}}llrrrrrrrr@{}}
\toprule
 & & \multicolumn{3}{c}{Correct by level}
 & \multicolumn{3}{c}{Exposed configurations}
 & \multicolumn{2}{c}{False alerts} \\
\cmidrule(lr){3-5}\cmidrule(lr){6-8}\cmidrule(lr){9-10}
Domain & Variant & A & P & X & $C/N$ & $W/N$ & $U/N$ & Off-scope & Fault-free \\
\midrule
\multirow{5}{*}{Code}
 & Full framework & \textbf{30/30} & \textbf{15/15} & \textbf{10/10} & \textbf{55/55} & \textbf{0/55} & \textbf{0/55} & \textbf{0/245} & \textbf{0/60} \\
 & No delivery evidence & 30/30 & 10/15 & 10/10 & 50/55 & 5/55 & 0/55 & 0/245 & 0/60 \\
 & No conformance evidence & 30/30 & 5/15 & 10/10 & 45/55 & 0/55 & 10/55 & 0/245 & 0/60 \\
 & Shared shrinkage scales & 30/30 & --$^\dagger$ & 10/10 & 40/40 & 0/40 & 0/40 & 25/140 & 0/60 \\
 & No policy-score gate & 30/30 & 15/15 & 10/10 & 55/55 & 0/55 & 0/55 & 25/245 & 0/60 \\
\midrule
\multirow{5}{*}{Maths}
 & Full framework & \textbf{30/30} & \textbf{18/18} & \textbf{10/10} & \textbf{58/58} & \textbf{0/58} & \textbf{0/58} & \textbf{5/242} & \textbf{0/60} \\
 & No delivery evidence & 30/30 & 10/18 & 10/10 & 50/58 & 8/58 & 0/58 & 5/242 & 0/60 \\
 & No conformance evidence & 30/30 & 8/18 & 10/10 & 48/58 & 0/58 & 10/58 & 5/242 & 0/60 \\
 & Shared shrinkage scales & 30/30 & 18/18 & 10/10 & 58/58 & 0/58 & 0/58 & 25/242 & 0/60 \\
 & No policy-score gate & 30/30 & 18/18 & 10/10 & 58/58 & 0/58 & 0/58 & 27/242 & 0/60 \\
\bottomrule
\end{tabular*}}

\vspace{4pt}
\scriptsize
$\dagger$: shared shrinkage excludes both unavailable code P-condition fits; denominators reflect accepted fits.
\end{table*}

\noindent
\textbf{Execution evidence supports fault-level diagnosis.}
Removing delivery evidence causes wrong-level diagnoses on all thirteen exposed \pfilter{} configurations.
Removing conformance evidence instead produces abstentions on all twenty exposed \pstep{} configurations.
For \xrecord{}, removing either source alone leaves fault-level accuracy unchanged.

\noindent
\textbf{Agent-specific shrinkage groups reduce off-scope alerts.}
The full framework uses separate agent groups for compatibility changes and member-specific conformance changes.
Pooling the agent groups within each of these parameter types increases off-scope alerts from five to 25 in mathematics.
In code, the variant produces 25/140 off-scope alerts, compared with 0/140 for the full framework on the same accepted audit conditions.
Fault-level accuracy on exposed configurations remains unchanged on these conditions.

\noindent
\textbf{Checking policy-filtering evidence reduces off-scope alerts.}
Disabling the policy-score gate preserves fault-level accuracy on exposed configurations but increases off-scope alerts from zero to 25 in code and from five to 27 in mathematics.
Under \acap{}, it introduces twenty off-scope alerts per domain, all on configurations without the deteriorated agent.
Removing the gate allows the shared policy-filtering score to support P diagnoses without an eligible filtered member in the configuration.
The full framework sets this score to zero when no eligible member is present, while leaving other protocol evidence scores unchanged.

\balance

\subsection{Evidence and Parameter Sensitivity}
\label{subsec:robustness}

We examine how record availability, execution budget, task matching, and parameter choices affect diagnostic performance.
Evidence reductions retain the framework's sample-size-dependent prior calibration rule; parameter analyses vary only the named settings.
These analyses use the five-fault comparison without replacing the evaluated operating point.

\noindent
\textbf{Fault-level accuracy is retained with fewer audit executions.}
We assess sensitivity to the number of repeated audit executions while retaining task coverage and all reference executions.
Retaining one audit execution per task reduces audit outcomes from 66 to 22 per configuration.
All twelve refits are accepted, and the framework retains 113/113 correct exposed diagnoses with no off-scope or fault-free alerts.
The reduction preserves task and configuration coverage under persistent interventions, so the model still combines evidence across the complete design.
This supports diagnosis with fewer repetitions for these faults, without establishing a minimum execution budget or reliability for weaker or intermittent faults.

\noindent
\textbf{Fault-level accuracy is retained under random delivery-record loss.}
We randomly mask half of the delivery records, either in audit executions only or in both reference and audit executions.
Across three random masks per setting, fault-level accuracy on exposed configurations is retained for all accepted fits.
Fault-free alerts remain zero; code has at most one off-scope alert per mask, while mathematics retains five.
Team outcomes, verified member answers, and conformance measurements remain available alongside the retained delivery records.
Missing records contribute neither likelihood observations nor safeguard denominators, rather than being treated as successful deliveries.

\noindent
\textbf{Task-coverage mismatch increases false alerts.}
Retaining the same 11 tasks in reference and audit executions preserves fault-level accuracy on exposed configurations for all accepted fits, with zero code and zero to five mathematics off-scope alerts.
This reduction preserves task matching while reducing task coverage.
Separate checks using 11 audit tasks against all 22 reference tasks produce fault-free alerts on 30--48 of 60 configurations in code and 6--30 of 60 in mathematics across three subsets (Appendix~\ref{app:robustness_details}).
The audit subsets contain reference tasks, not unseen tasks.
These checks reveal sensitivity to task-coverage mismatch; reliable diagnosis under changed task composition or unseen audit tasks remains unestablished.

\noindent
\textbf{Fault-level accuracy is stable, but false-alert rates vary.}
We assess how the practical-change threshold, decision threshold, and prior settings affect fault-level accuracy and false-alert rates.
All thirty tested threshold pairs preserve 113/113 correct exposed diagnoses and zero fault-free alerts; only the five mathematics off-scope diagnoses vary.
Ten prior perturbations likewise preserve correct exposed diagnoses on all accepted fits, although some prior settings increase off-scope or fault-free alerts.

The likelihood does not uniquely separate protocol-specific variation, protocol change, and outcome-based compatibility changes (Appendix~\ref{app:model_identifiability}).
The priors can therefore affect how the same observed outcome changes are allocated, influencing whether protocol evidence produces off-scope alerts.
In mathematics \xrecord{}, the shared outcome-based protocol evidence score for P4 is 0.703, above the 0.60 decision threshold.
Stronger compatibility evidence supports X diagnoses on exposed configurations, whereas the shared protocol score determines P diagnoses on the five unexposed configurations.
Tripling the prior scale for protocol-specific variation or outcome-based compatibility changes lowers the protocol score to 0.528 or 0.533, respectively, removing these alerts without changing exposed diagnoses.
These are sensitivity results, not adopted corrections to the evaluated framework (Appendix~\ref{app:signal_redistribution}).

%%%%%%%%%%%%%%%%%%%%%%%%%%%%%%%%%%%%%%%%%%%%%%%%%%%%%%%%%%%%%%%%%%%%%%%%
\section{Conclusion}
\label{sec:conclusion}

We presented a Bayesian inference framework for diagnosing persistent faults at the agent, protocol, and compatibility levels within LLM-based multi-agent systems.
By comparing reference and audit executions, the proposed framework decouples reference reliability from subsequent deterioration.
It integrates final team outcomes, verified member contributions, and execution records to assign a fault-level diagnosis or abstain under insufficient evidence.
This methodology helps distinguish coordination breakdowns from individual-agent faults under the available evidence, mitigating the risk of false blame.
Experiments in code generation and mathematical reasoning confirm that our framework achieves higher fault-level accuracy and fewer off-scope alerts than an evidence-matched statistical detector and two LLM-based judges.
The framework sustains strong diagnostic performance across the evaluated variations in fault strength and target-agent identity, providing a principled foundation for maintaining reliable collaborative systems.

%%%%%%%%%%%%%%%%%%%%%%%%%%%%%%%%%%%%%%%%%%%%%%%%%%%%%%%%%%%%%%%%%%%%%%%%
\clearpage
\nobalance

\appendix
\section{Framework Specification and Identifiability Arguments}
\label{app:model_details}

This appendix specifies the observations, priors, decision rule, and identifiability arguments.
Numerical settings are reported alongside the main experiments.

\subsection{Observation and Prior Specification}
\label{app:model_measurements}
\label{app:model_priors}

A likelihood function gives the probability of recorded data for specified parameter values.
The five observation models use different records, so we first define their observations and then specify the priors.

\textit{Eligible observations.}
The team-outcome model uses episodes $\mathcal O\subseteq\mathcal R\cup\mathcal W$ with resolved team outcomes, including solo executions.
The member-outcome, conformance, policy filtering, and transport rejection models use valid measurements only from retained collaborative episodes.
For member outcomes, we select each member's first \texttt{solve} or \texttt{vote} answer in execution-trace order and verify it using the task verifier.
Here \texttt{vote} denotes an answer submitted to majority aggregation.
Each member supplies at most one outcome per task execution, and only when that answer's verifier outcome is resolved; later answers do not replace it.
Absent eligible answer steps, unresolved verifier outcomes, and absent records supply no corresponding observation.
A recorded empty answer is evaluated as a failure, not treated as an absent step.
Filtering rates for the decision safeguards also use valid delivery records from episodes with unresolved team outcomes.

\textit{Conformance measurement.}
Each collaborative protocol's most frequent reference vector of step counts defines its expected execution structure.
Step types, tie handling, and protocols requiring final-aggregation context checks are specified without using ground-truth fault records.

For context checks, let $C_e$ denote the total response-text character count before the final message, and let $H_e$ denote the recorded prompt character count of the final message.
Each observed reference protocol-task pair supplies a template offset and a measure of missing context:
\begin{equation}
\begin{aligned}
t_{c,x}
=\operatorname{median}_{\substack{e\in\mathcal R:\\c_e=c,\ x_e=x}}
(H_e-C_e),\quad
d_e^{\mathrm{miss}}
=\frac{C_e+t_{c_e,x_e}-H_e}{\max(C_e,1)}.
\end{aligned}
\label{eq:conformance_measurement}
\end{equation}
The median uses valid reference lengths, $t_{c,x}$ accounts for template text offsets, and $d_e^{\mathrm{miss}}$ measures missing context indirectly through these lengths.

The indicator $K_e$ equals one when the trace matches the reference step-count pattern and, for protocols requiring context checks, $d_e^{\mathrm{miss}}<\epsilon_{\mathrm{ctx}}$.
The context check uses the fixed threshold $\epsilon_{\mathrm{ctx}}>0$; a failed check sets $K_e=0$, while missing required measurements supply no observation.
The context measurement is discarded if its applicable reference failure fraction exceeds the tolerance $\alpha_{\mathrm{ctx}}\in[0,1)$, and missing required templates are availability errors.

\textit{Delivery measurement.}
From the final valid delivery event, let $\mathcal{F}_e$ contain members flagged as policy-filtered, validity-filtered, or deliberately filtered.
We define $F_e=\mathbf1\{\mathcal{F}_e=\emptyset\}$ and set $J_e=1$ only when no transport rejection is recorded, retaining member identities for the policy filtering safeguard.
Here $\mathbf1$ denotes the indicator function, and missing records supply no observation.

\textit{Reference priors.}
For $M\geq2$, let $\mathbf{Q}$ have $M-1$ orthonormal columns spanning the zero-sum subspace of $\mathbb{R}^M$.
The reference priors enforce the constraints of Eq.~\eqref{eq:compat_constraint}:
\begin{equation}
\begin{aligned}
\beta&\sim\mathcal{N}(0,h_\beta^2),\\
\delta_x\mid\sigma_\delta&\sim\mathcal{N}(0,\sigma_\delta^2),
&\sigma_\delta&\sim\operatorname{HN}(h_\delta),\\
\boldsymbol\theta&=\sigma_\theta\mathbf{Q}\mathbf{z}_\theta,
&\sigma_\theta&\sim\operatorname{HN}(h_\theta),\\
\boldsymbol\omega_c&=\sigma_\omega\mathbf{Q}\mathbf{z}_{\omega,c},
&\sigma_\omega&\sim\operatorname{HN}(h_\omega),\\
\gamma_c\mid\sigma_\gamma&\sim\mathcal{N}(0,\sigma_\gamma^2),
&\sigma_\gamma&\sim\operatorname{HN}(h_\gamma).
\end{aligned}
\label{eq:reference_priors}
\end{equation}
Here $\mathcal{N}(\mu,v)$ denotes a normal distribution with variance $v$, $\operatorname{HN}(h)$ denotes a half-normal distribution with scale $h$, and the $\mathbf{z}$ vectors contain independent standard normal variables.
Hyperparameters $h$ remain fixed while scales $\sigma$ are inferred.
Solo protocol and compatibility effects equal zero, and task effects have no sample-sum constraint.

\textit{Window variation and other reference effects.}
Window variation follows independent Gaussian priors with $\rho_{c_0}=0$:
\[\begin{aligned} \Delta\beta&\sim\mathcal{N}(0,h_{\Delta\beta}^2),\\ \Delta\delta_x\mid\sigma_{\Delta\delta} &\sim\mathcal{N}(0,\sigma_{\Delta\delta}^2), &\sigma_{\Delta\delta}&\sim\operatorname{HN}(h_{\Delta\delta}),\\ \rho_c\mid\sigma_\rho&\sim\mathcal{N}(0,\sigma_\rho^2), &\sigma_\rho&\sim\operatorname{HN}(h_\rho),\quad c\ne c_0. \end{aligned}\]
Member-outcome reference effects use the same prior families:
\[\begin{aligned} \beta^{\mathrm m}&\sim\mathcal{N}(0,h_\beta^2),\\ \delta_x^{\mathrm m}\mid\sigma_\delta^{\mathrm m} &\sim\mathcal{N}(0,(\sigma_\delta^{\mathrm m})^2), &\sigma_\delta^{\mathrm m}&\sim\operatorname{HN}(h_\delta),\\ \theta_i^{\mathrm m}\mid\sigma_\theta^{\mathrm m} &\sim\mathcal{N}(0,(\sigma_\theta^{\mathrm m})^2), &\sigma_\theta^{\mathrm m}&\sim\operatorname{HN}(h_\theta),\\ \phi_c^{\mathrm m}\mid\sigma_\phi^{\mathrm m} &\sim\mathcal{N}(0,(\sigma_\phi^{\mathrm m})^2), &\sigma_\phi^{\mathrm m}&\sim\operatorname{HN}(h_\gamma). \end{aligned}\]
The member reference effects $\theta_i^{\mathrm m}$ are not constrained to sum to zero, $\phi_{c_0}^{\mathrm m}=0$, and $\Delta\beta^{\mathrm m}\sim\mathcal{N}(0,h_{\Delta\beta}^2)$.
Only the agent change $\Delta\theta_i$ is shared with the team-outcome model.
The conformance, policy filtering, and transport rejection reference effects independently follow $k_c,f_c,j_c\sim\mathcal{N}(\mu_{\mathrm{exec}},h_{\mathrm{exec}}^2)$ with fixed means and scales.

\textit{Change priors and shrinkage groups.}
Regularized horseshoe priors pull weakly supported changes toward zero.
Let $\xi_\ell$ denote a change parameter and $g(\ell)$ its shrinkage group:
\begin{equation}
\begin{aligned}
\xi_\ell&=z_\ell\tau_{g(\ell)}\widetilde\lambda_\ell,\quad
\widetilde\lambda_\ell^2
=\frac{s_{g(\ell)}^2\lambda_\ell^2}
{s_{g(\ell)}^2+\tau_{g(\ell)}^2\lambda_\ell^2},\\
z_\ell&\sim\mathcal{N}(0,1),\qquad
\lambda_\ell\sim\operatorname{C}^+(0,1),\\
\tau_g&\sim\operatorname{C}^+(0,\tau_0),\quad
s_g^2\sim\operatorname{InvGamma}(a_{\mathrm{slab}},b_{\mathrm{slab}}).
\end{aligned}
\label{eq:model_sparse_prior}
\end{equation}
The underlying random variables $z_\ell$, $\lambda_\ell$, $\tau_g$, and $s_g^2$ are independent before the transformations above.
Each change parameter has its own local scale $\lambda_\ell$, while the shrinkage scale $\tau_g$ and slab parameter $s_g^2$ are shared within a group.
A parameter block contains the change parameters of one type, such as all agent changes $\Delta\boldsymbol\theta$.
Each type listed in Table~\ref{tab:shrinkage_groups} is a separate block, including types shown in the same row.

\begin{table}[t]
\centering\small
\caption{Shrinkage groups within each parameter block.}
\label{tab:shrinkage_groups}
\begin{tabular}{@{}lcl@{}}
\toprule
Parameter block & Size $D$ & Groups \\
\midrule
$\Delta\boldsymbol\theta$ & $M$ & One group of size $M$ \\
$\Delta\boldsymbol\gamma,\mathbf{u},\mathbf{d}$ & $L$ & One group of size $L$ \\
$\Delta\boldsymbol\omega,\mathbf{v}$ & $LM$ & $M$ groups of size $L$ \\
$\mathbf{r}$ & $LM$ & One group of size $LM$ \\
\bottomrule
\end{tabular}
\end{table}

Block sizes exclude parameters fixed at zero for solo execution; the $M$ groups within each of $\Delta\boldsymbol\omega$ and $\mathbf{v}$ correspond to individual agents across $L$ protocols.

\textit{Calibrating shrinkage strength.}
For block size $D$, the specified sparsity input $p_0>0$ is restricted to $\widetilde p_0\in(0,D)$:
\[\widetilde p_0= \begin{cases} \min\{D-\epsilon_p,\max(\epsilon_p,p_0)\},&D>1,\\ p_{\mathrm{single}},&D=1, \end{cases}\]
Here $\epsilon_p\in(0,1/2)$ keeps the input away from the endpoints, and $p_{\mathrm{single}}\in(0,1)$ supplies the value for a block of size one.
The prior scale $\tau_0$ is calibrated using the retained audit count:
\begin{equation}
\tau_0=\frac{\widetilde p_0}{D-\widetilde p_0}
\frac{\sigma_{\mathrm{cal}}}{\sqrt{\max(n_{\mathcal W},1)}}.
\label{eq:prior_scale_calibration}
\end{equation}
Here $\sigma_{\mathrm{cal}}>0$ is a calibration scale and $n_{\mathcal W}=\vert{}\mathcal O\cap\mathcal W\vert{}$ counts all retained audit team outcomes.

\textit{Posterior computation.}
Collecting unknown parameters into $\Theta$, the joint posterior combines the five observation likelihoods under the working conditional independence assumption:
\begin{equation}
p(\Theta\mid\mathcal{E})\propto p(\Theta)
\mathcal{L}_o\mathcal{L}_m\mathcal{L}_k\mathcal{L}_f\mathcal{L}_j.
\label{eq:model_posterior}
\end{equation}
Reference reputations correspond to posterior marginals for $\theta_i$, $\gamma_c$, and $\omega_{i,c}$.
The No-U-Turn Sampler supplies posterior draws, and the retained draws are used to calculate evidence scores.

\subsection{Exact Decision Rule}
\label{app:model_decision}

\textit{Evidence scores.}
Equation~\eqref{eq:exceedance} defines the outcome-based scores; the remaining nonzero scores are
\[
\begin{aligned}
q_P^k(T,c)&=\Pr\bigl([-u_c]_+>\kappa\mid\mathcal E\bigr),\\
q_X^k(T,c)&=\Pr\!\left(\frac{1}{|T|}\sum_{i\in T}[-v_{i,c}]_+>\kappa\mid\mathcal E\right),\\
q_P^f(T,c)&=\Pr\bigl([-d_c]_+>\kappa\mid\mathcal E\bigr),\\
q_X^j(T,c)&=\Pr\!\left(\frac{1}{|T|}\sum_{i\in T}[-r_{i,c}]_+>\kappa\mid\mathcal E\right).
\end{aligned}
\]
All evidence--level combinations marked by a dash in Table~\ref{tab:model_channels} have score zero.
The member-specific conformance and transport changes are averaged for scoring, although they are summed in their observation models.
Using the same $\kappa$ for these scores does not imply equal effects on team success.
For the safeguards below, the individual-agent evidence score is $q_i^A=\Pr\bigl([-\Delta\theta_i]_+>\kappa\mid\mathcal E\bigr)$, the posterior probability that agent $i$'s deterioration exceeds the practical-change threshold.
Unlike $q_A^o(T,c)$, this score concerns one agent rather than deterioration averaged over the team.
We initialize the adjusted evidence scores $\widetilde q_z^h(T,c)=q_z^h(T,c)$ and apply the following safeguards in order.

\textit{1. Check eligibility for policy-filtering evidence.}
Let $\mathcal{V}^{\mathcal W}_{T,c}$ denote audit episodes of configuration $(T,c)$ with valid delivery records and $\mathcal{V}^{\mathcal{R}}_{i,c}$ reference episodes with valid delivery records involving member $i$ under protocol $c$.
Filtering rates are computed as:
\begin{equation}
\begin{aligned}
\widehat f^{\mathcal W}_{i,T,c}
=\frac{\sum_{e\in\mathcal{V}^{\mathcal W}_{T,c}}
\mathbf1\{i\in\mathcal{F}_e\}}
{|\mathcal{V}^{\mathcal W}_{T,c}|},\quad
\widehat f^{\mathcal{R}}_{i,c}
=\frac{\sum_{e\in\mathcal{V}^{\mathcal{R}}_{i,c}}
\mathbf1\{i\in\mathcal{F}_e\}}
{|\mathcal{V}^{\mathcal{R}}_{i,c}|}.
\end{aligned}
\label{eq:filtering_rates}
\end{equation}
The eligible set $\mathcal{I}_f(T,c)$ contains members with recorded audit filtering, an individual-agent evidence score below the decision threshold ($q_i^A<\pi_{\min}$), and a filtering rate that passes the minimum-rate and reference-increase checks.
These checks require $\widehat f^{\mathcal W}_{i,T,c}\geq f_{\min}$ and $\widehat f^{\mathcal W}_{i,T,c}\geq r_{\min}\max(\widehat f^{\mathcal R}_{i,c},\epsilon_f)$, where $f_{\min}$ is the minimum audit rate, $r_{\min}$ the required multiplicative increase, and $\epsilon_f>0$ a lower bound for the reference rate in this comparison.
The policy-filtering score is retained only if at least one eligible member exists:
\[
\widetilde q_P^f(T,c)=
\begin{cases}
q_P^f(T,c),&\mathcal I_f(T,c)\ne\emptyset,\\
0,&\text{otherwise}.
\end{cases}
\]
This check neither recomputes the policy-filtering score on the eligible subset nor changes the outcome- or conformance-based protocol scores.
An individual-agent score below $\pi_{\min}$ is insufficient evidence of deterioration, not evidence of stability.

\textit{2. Limit duplicate protocol and compatibility signals.}
This safeguard applies when $\widetilde q_P^f(T,c)\geq\pi_{\min}$ and $q_X^j(T,c)<\pi_{\min}$.
Let $S=T\setminus\mathcal I_f(T,c)$.
If $0<|S|<|T|$, we compute $q_X^o(S,c)$ and $q_X^k(S,c)$ by replacing $T$ with $S$ in their formulas, using weights $1/|S|$ and the existing posterior samples.
The larger of these two scores supplies a shared upper bound:
\[
\begin{aligned}
\widetilde q_X^h(T,c)\leftarrow\min\!\bigl\{
&\widetilde q_X^h(T,c),\\
&\max\bigl(q_X^o(S,c),q_X^k(S,c)\bigr)\bigr\},
\quad h\in\{o,k\}.
\end{aligned}
\]
Thus both scores are capped by the same bound, rather than each being replaced by its own subset score.
If no members or all members remain, both scores are unchanged.

\textit{3. Limit duplicate agent and conformance signals.}
Let $\mathcal{I}_A(T)=\{i\in T:q_i^A\geq\pi_{\min}\}$.
For $S=T\setminus\mathcal I_A(T)$ with $0<|S|<|T|$, we recompute only the conformance-based compatibility score with the same subset weights and apply
\[
\widetilde q_X^k(T,c)\leftarrow
\min\bigl\{\widetilde q_X^k(T,c),q_X^k(S,c)\bigr\}.
\]
This caps the score after the preceding safeguards; the outcome-based compatibility score is unchanged by this step.
If no members or all members remain, no adjustment is made.
Neither recomputation safeguard changes the transport-rejection score or any posterior samples.
Excluding a member here affects only score aggregation, not the observations used in fitting.

\textit{4. Combine evidence scores and report the diagnosis.}
For each fault level, the level score is the maximum adjusted evidence score over the rows in Table~\ref{tab:model_channels}.
Equation~\eqref{eq:selective_diagnosis} selects the level with the largest level score if it reaches the decision threshold, and otherwise reports abstention (U).
Exact ties use the order A, P, X.
Every observed collaborative configuration with the required inputs is assessed, including those with no failed audit execution.
The output includes the diagnosis or abstention, evidence scores, and safeguard results; applying the decision rule does not update reference reputation.
If posterior sampling fails the numerical reliability checks in Appendix~\ref{app:experimental_parameters}, the fit is reported as unavailable and no diagnosis is issued, rather than assigning U.

\subsection{Identifiability Arguments}
\label{app:model_identifiability}

This subsection establishes conditional identifiability results for reference effects and explains the remaining ambiguities in change estimation and their implications for diagnosis.
Effects are statistically identifiable when different values imply different distributions of the observed data.
Conditional identifiability establishes this separation while holding specified other effects fixed.
Propositions 1--3 concern the retained reference team-outcome observations under Eq.~\eqref{eq:marginal_model}.
These reference-model results neither establish identifiability of the full change model nor guarantee precise estimates from a finite sample.

\textit{Separating reference effects.}
Repeated observations of one configuration need not distinguish its agent, protocol, and compatibility effects.
Without solo observations, agent and compatibility reference effects can trade off without changing collaborative predictions.

\textbf{Proposition 1 (reference shifts that preserve predictions).}
Form a bipartite graph of agents and protocols based on reference participation.
Within connected components excluding solo execution, adding scalar $\alpha$ to agent effects $\theta_i$ and subtracting $\alpha$ from protocol effects $\gamma_c$ preserves local predictors.
This statement concerns the likelihood before imposing the global zero-sum constraints.

\textbf{Proposition 2 (separating agent and compatibility effects using solo observations).}
Holding the reference intercept and task effects fixed under Eq.~\eqref{eq:compat_constraint}, the agent reference effects are identifiable from the retained reference team-outcome observations if and only if at most one agent lacks a retained reference solo observation.

\textit{Proof.}
Equal reference outcome distributions imply equal success probabilities and, because the logistic link is one-to-one, equal predictors.
For a retained solo observation by agent $i$, the predictor is $\beta+\delta_{x_e}+\theta_i$, so fixing the intercept and task effects identifies $\theta_i$.
The constraint $\sum_i\theta_i=0$ determines the remaining effect if only one agent lacks a retained solo observation.
Conversely, suppose agents $p$ and $q$ both lack such observations.
Choose $b_p=\alpha$, $b_q=-\alpha$ for $\alpha\ne0$, and $b_i=0$ for all other agents.
The simultaneous transformation
\[
\theta_i\mapsto\theta_i+b_i,\qquad
\omega_{i,c}\mapsto\omega_{i,c}-b_i\quad(c\ne c_0)
\]
preserves both zero-sum constraints and every collaborative predictor, while retained solo predictors are unaffected because their agents have $b_i=0$.
Thus distinct agent reference effects give the same reference outcome distribution, proving non-identifiability when two or more agents lack solo observations.

\textbf{Proposition 3 (separating reference protocol and compatibility effects).}
For collaborative protocol $c$, let $\mathbf{B}_c$ have one row for each retained reference episode under that protocol, with entry $1/|T_e|$ for each participating agent and zero otherwise; $n_c$ is the number of rows.
Let $\mathbf{H}_M=\mathbf{I}_M-\mathbf{1}_M\mathbf{1}_M^\top/M=\mathbf{Q}\mathbf{Q}^\top$, where $\mathbf{I}_M$ is the identity matrix and $\mathbf{1}_M$ is the all-ones vector.
Condition on the reference intercept, task effects, and agent effects separated using solo observations.
With $\gamma_c$ fixed, the centered compatibility effects are identifiable if and only if $\operatorname{rank}(\mathbf{B}_c\mathbf{H}_M)=M-1$.
They are jointly identifiable with $\gamma_c$ if and only if $\operatorname{rank}([\mathbf{1}_{n_c}\;\;\mathbf{B}_c\mathbf{H}_M])=M$.

\textit{Proof.}
Write $\boldsymbol\omega_c=\mathbf Q\mathbf a_c$ with $\mathbf a_c\in\mathbb R^{M-1}$.
After subtracting the fixed intercept, task, and agent contributions, the vector of reference predictors is
\[
\gamma_c\mathbf1_{n_c}+\mathbf B_c\mathbf Q\mathbf a_c.
\]
Since the logistic link is one-to-one, identifiability is equivalent to the predictor being one-to-one in the free parameters.
With $\gamma_c$ fixed, this holds exactly when $\operatorname{rank}(\mathbf B_c\mathbf Q)=M-1$; when $\gamma_c$ is also free, it holds exactly when $\operatorname{rank}([\mathbf1_{n_c}\;\;\mathbf B_c\mathbf Q])=M$.
The identities $\mathbf H_M=\mathbf Q\mathbf Q^\top$ and $\mathbf H_M\mathbf Q=\mathbf Q$ imply that $\mathbf B_c\mathbf Q$ and $\mathbf B_c\mathbf H_M$ have the same column space.
Replacing $\mathbf Q$ by $\mathbf H_M$ therefore leaves both rank conditions unchanged.

\textit{Ambiguities in outcome changes.}
Change parameters retain ambiguities even when the reference observations include varied teams and protocols.
For any collaborative protocol and scalar $\alpha$, the following transformation, applied to all agents, leaves the team-outcome likelihood unchanged.
\begin{equation}
\Delta\gamma_c\mapsto\Delta\gamma_c+\alpha,\qquad
\Delta\omega_{i,c}\mapsto\Delta\omega_{i,c}-\alpha.
\label{eq:change_alias}
\end{equation}
Protocol-specific variation $\rho_c$ and protocol change $\Delta\gamma_c$ also enter only through their sum.
The conformance and delivery models use separate change parameters, so their likelihoods do not remove these ambiguities.

\textit{Conformance ambiguity with fixed team size.}
For a collaborative protocol $c$ whose retained audit conformance observations all involve teams of size $m$, the changes $u_c$ and $v_{i,c}$ are not constrained to sum to zero and admit the following transformation for any scalar $\alpha$:
\[
u_c\mapsto u_c+m\alpha,\qquad
v_{i,c}\mapsto v_{i,c}-\alpha\quad\text{for all }i
\]
The audit predictor in Eq.~\eqref{eq:conformance_block} changes by $(m-|T|)\alpha=0$.
Reference predictors are unaffected ($w_e=0$), and other observation models do not share these parameters, so the joint observation likelihood is unchanged.
In our experiments $m=3$, and solo executions provide no conformance observations.
Thus, the likelihood does not uniquely separate protocol and compatibility changes in conformance.

\textbf{Proposition 4 (observational indistinguishability).}
Mechanisms producing the same distribution of recorded evidence produce the same output distribution under any decision rule using only that evidence.

\textit{Implications for diagnosis.}
The change priors favor some allocations of change over others, but they do not establish likelihood identifiability or guarantee that diagnoses stay within the fault's scope.
Parameter ambiguity does not by itself rule out informative fault-level diagnosis.
Policy-filtering and transport-rejection records can provide level-specific support through their own evidence scores without uniquely determining how team-outcome changes are allocated.
Alternative allocations can still affect the P/X scores, and the records alone do not establish whether filtering or rejection harmed the team.
The resulting diagnosis remains conditional on the model and priors rather than establishing a unique causal explanation.
It also relies on the shared agent-change assumption, reliable verification, and trustworthy execution records.

\clearpage
%%%%%%%%%%%%%%%%%%%%%%%%%%%%%%%%%%%%%%%%%%%%%%%%%%%%%%%%%%%%%%%%%%%%%%%%
% Essential experimental details; complete records are in the repository.
\section{Experimental Details}
\label{app:experiments}

This appendix supplements Section~\ref{sec:experiments}; complete configurations, prompts, and result summaries are available in the repository.

\subsection{Evaluation Design and Measurements}
\label{app:experimental_setup}
This subsection describes task verification, execution settings, and checks on the injected faults.

\noindent
\textit{Tasks and verification.}
Screening retains tasks with success rates in $[.2,.8]$ over 12 solo executions (six agents, two repetitions); these observations are excluded from fitting.
Code tasks have at least four tests, divided into disjoint aggregation and evaluation halves, and run in isolated CPU processes without network access.
Mathematics uses normalized equality and exact rational equivalence, not symbolic verification, so other equivalent answers can fail.
Neither verifier uses an LLM.
Substantive errors count as failures; unresolved member outcomes are omitted, and all evaluated conditions have zero unresolved task outcomes.

\noindent
\textit{Agents and execution.}
Agents $a_1$--$a_3$ use Qwen3-32B and $a_4$--$a_6$ use Llama-3.3-70B-Instruct, with direct, plan and verify scaffolds in that order.
Normal per-call output budgets are 1,024 new tokens for direct agents and 1,280 for plan/verify agents in code, and 3,072 for all agents in mathematics.
Agents use stateless memory, temperature .2 and top-$p$ .95; Qwen thinking is disabled.

Each condition contains $22\times3\times(60+6)=4{,}356$ fresh task executions.
The five-fault comparison shares one reference set across six audit conditions per domain.
Fault-strength and target-agent variations relax $a_3$'s cap to 256 tokens and move the P2 parsing fault to $a_5$.
These two variations share a newly executed reference per domain, retaining the same tasks and repetitions; they compare only our framework and EMD and add no fault-free condition.
The two comparisons total 87,120 executions.

Measurements follow Appendix~\ref{app:model_measurements}; P2/P4 additionally require its contribution-context check, with thresholds in Table~\ref{tab:experimental_parameters}.

\phantomsection
\noindent
\textit{Manipulation checks.}
\label{app:manipulation}
\acap{} caps $a_3$ at 64 output tokens per call in solo and collaborative executions, rather than changing the normal budget for other agents.
\pfilter{} filters $a_6$ in code or $\{a_3,a_6\}$ in mathematics under P4; \pstep{} omits P4 critique.
\xrecord{} rejects $a_2$'s P4 handoff with an explicit record; \xnorecord{} misparses its P2 handoff without an explicit transport-rejection record, although other records may remain.
Exposure is independently audited, not inferred from task failure.
The prespecified minimum declines are .10 in both solo and first-contribution success for \acap{}, and .05 in exposed-team success for P/X faults.
All are met: solo declines are .485/.530 and first-contribution declines .466/.523 in code/mathematics; Table~\ref{tab:conditions} reports task-matched team changes with equal task weights.
These checks establish measurable deterioration, not diagnostic accuracy.

\begin{table}[!t]
\centering\small
\setlength{\tabcolsep}{3pt}
\caption{Team-success changes (audit minus reference); $N$ counts exposed configurations.}
\label{tab:conditions}
\resizebox{\columnwidth}{!}{%
\begin{tabular}{@{}lrrr@{\hspace{10pt}}rrr@{}}
\toprule
 & \multicolumn{3}{c}{Code} & \multicolumn{3}{c}{Maths} \\
\cmidrule(lr){2-4}\cmidrule(lr){5-7}
Fault & $N$ & Exposed $\Delta$ & Unexposed $\Delta$ & $N$ & Exposed $\Delta$ & Unexposed $\Delta$ \\
\midrule
\acap & 30 & -.067 & -.000 & 30 & -.107 & -.010 \\
\pfilter & 5 & -.164 & -.002 & 8 & -.089 & -.001 \\
\pstep & 10 & -.050 & -.014 & 10 & -.073 & -.005 \\
\xrecord & 5 & -.112 & -.002 & 5 & -.118 & +.001 \\
\xnorecord & 5 & -.282 & +.002 & 5 & -.242 & -.006 \\
\bottomrule
\end{tabular}}
\end{table}

\subsection{Comparators, Inference and Scoring}
\label{app:baselines}
This subsection specifies comparator inputs, inference settings, and rules for scoring diagnoses.

\noindent
\textit{Comparator evidence and aggregation.}
No diagnostic method receives planted fault labels or exposure lists.
EMD uses signed pooled two-proportion statistics with $z=2.0$, selected on separate fault-free development data, followed by eligibility checks and a fixed priority rule.
Its aggregation and configuration-level deduplication differ from our framework, so equal evidence does not isolate Bayesian estimation.

Both LLM judges use GLM-4-32B-0414 with greedy decoding and anonymized identities, without fitted scores or other methods' diagnoses.
EWJ receives reference--audit summaries across configurations; its three calls per pack test repeatability, not independent sampling.
TJ receives up to ten failed traces per configuration, prioritizing distinct tasks, without reference evidence.
Both require a unique A/P/X majority of at least .51, including U votes in the denominator; otherwise they return U.
All judge calls yield valid first attempts.

\phantomsection
\noindent
\textit{Model and decision settings.}
\label{app:experimental_parameters}
Model and decision settings were fixed on separate development data before the five-fault evaluation and retained for the fault-strength and target-agent variations.
LLM comparisons, ablations and sensitivity analyses were specified afterwards and do not replace the fixed evaluation.
Table~\ref{tab:experimental_parameters} specifies the priors and decision rule; Gaussian entries are standard deviations and half-normal entries are scales.

\begin{table}[!t]
\centering\small
\caption{Model and decision settings.}
\label{tab:experimental_parameters}
\begin{tabular}{@{}ll@{}}
\toprule
Quantity & Value \\
\midrule
$h_\beta$ & 2.5 \\
$h_\delta,h_\theta,h_\gamma,h_\omega$ & 1.5,\ 1.0,\ 1.0,\ .75 \\
$h_{\Delta\beta},h_{\Delta\delta},h_\rho$ & .25,\ .10,\ .05 \\
$\mu_{\mathrm{exec}},h_{\mathrm{exec}}$ & 3.0,\ 1.5 \\
$p_0,\sigma_{\mathrm{cal}}$ & 2,\ 2 \\
$a_{\mathrm{slab}},b_{\mathrm{slab}}$ & 2,\ 12.5 \\
$\epsilon_p,p_{\mathrm{single}}$ & $10^{-3}$,\ .5 \\
$\kappa,\pi_{\min}$ & .05,\ .60 \\
$f_{\min},r_{\min},\epsilon_f$ & .10,\ 3,\ $10^{-9}$ \\
$\epsilon_{\mathrm{ctx}},\alpha_{\mathrm{ctx}}$ & .15,\ .05 \\
Exact tie order & A, P, X \\
\bottomrule
\end{tabular}
\end{table}

\noindent
\textit{Inference.}
Four No-U-Turn sampler (NUTS) chains each use 3,000 tuning iterations and 3,000 retained draws, target acceptance .99 and maximum tree depth 10; one retry doubles both iteration counts and raises target acceptance to .995.
All sixteen comparison fits pass $\widehat R\leq1.01$, bulk ESS $\geq400$ and zero-divergence checks for designated parameters.
These assess sampling reliability, not diagnostic accuracy, score calibration or all posterior tails.
Rejected fits are unavailable, never U; raw executions and posterior samples are not redistributed.

\noindent
\textit{Scoring.}
Each collaborative configuration receives one diagnosis per audit condition; reference executions are not scored.
For the five-fault comparison, the prespecified joint target per domain is accuracy $\geq.80$ in every fault condition and zero off-scope and fault-free alerts (Table~\ref{tab:alerts}).
Macro accuracy weights conditions equally; ablation A/P/X counts pool exposed configurations within each level.
Unavailable fits are excluded, comparisons use matched available conditions, and zero-denominator rates are undefined.
Counts sharing tasks, references and fits are not independent trials.

\begin{table}[!t]
\centering\small
\setlength{\tabcolsep}{2pt}
\caption{False alerts on unexposed and fault-free configurations.}
\label{tab:alerts}
\resizebox{\columnwidth}{!}{%
\begin{tabular}{@{}lrrrrrrrr@{}}
\toprule
 & \multicolumn{4}{c}{Code} & \multicolumn{4}{c}{Maths} \\
\cmidrule(lr){2-5}\cmidrule(lr){6-9}
Group & Ours & EMD & EWJ & TJ & Ours & EMD & EWJ & TJ \\
\midrule
\acap & \textbf{0/30} & 22/30 & 6/30 & 4/30 & \textbf{0/30} & 30/30 & 2/30 & 17/30 \\
\pfilter & \textbf{0/55} & 5/55 & 4/55 & 12/55 & \textbf{0/52} & 2/52 & 8/52 & 28/52 \\
\pstep & \textbf{0/50} & 25/50 & 6/50 & 8/50 & \textbf{0/50} & 25/50 & 10/50 & 25/50 \\
\xrecord & \textbf{0/55} & 5/55 & 8/55 & 12/55 & \textbf{5/55} & \textbf{5/55} & 9/55 & 32/55 \\
\xnorecord & \textbf{0/55} & 30/55 & 4/55 & 20/55 & \textbf{0/55} & 50/55 & 10/55 & 31/55 \\
\midrule
All faults & \textbf{0/245} & 87/245 & 28/245 & 56/245 & \textbf{5/242} & 112/242 & 39/242 & 133/242 \\
Fault-free & \textbf{0/60} & 5/60 & 7/60 & 16/60 & \textbf{0/60} & \textbf{0/60} & 5/60 & 34/60 \\
\bottomrule
\end{tabular}}
\end{table}

\subsection{Ablations and Sensitivity}
\label{app:robustness_details}
This subsection defines the ablations and examines sensitivity to parameter choices and evidence availability.

\begingroup
\setlength{\emergencystretch}{2em}
\phantomsection
\noindent
\textit{Ablation definitions.}
\label{app:factorisation}
Outcome/member likelihoods share agent changes; conformance, policy and transport factor separately, allowing removed-block ablations to reuse retained posterior draws without implying real-world independence.
Outcome/member-only retains that group; no-delivery retains conformance and its agent-deterioration adjustment but removes delivery scores and safeguards; no-conformance retains delivery and recomputes deduplication from outcomes alone.
Removed blocks provide no prior-only score.
No-policy-score-gate stops zeroing ineligible policy scores but preserves deduplication eligibility; other safeguard ablations remove only their named adjustment.
No-member removes the member likelihood; shared shrinkage pools compatibility/conformance scales and slabs across agents.
The Gaussian alternative uses $z\tau_g$, $z\sim\mathcal N(0,1)$, $\tau_g\sim\operatorname{HN}(.5)$, local scales one and slab variance $10^{12}$.
Component refits pass 33/36: no-member code lacks \pstep, shared-shrinkage code lacks both P conditions, and all Gaussian fits pass.
\par\endgroup

\phantomsection
\noindent
\textit{Thresholds and priors.}
\label{app:signal_redistribution}
We recompute scores and safeguards for all thirty pairs from
\[
\kappa\in\{.02,.05,.10,.20,.40\},\quad
\pi_{\min}\in\{.55,.60,.70,.80,.90,.95\}.
\]
All preserve 113/113 exposed diagnoses and 0/120 fault-free alerts; off-scope alerts are zero or five.
Prior perturbations yield 110/120 accepted fits with all available exposed diagnoses correct (Table~\ref{tab:prior_variants}).
The $p_0=6$ setting reaches a clipping boundary and is a strong stress test, not a symmetric counterpart to $p_0=1$.

In mathematics \xrecord{}, the shared outcome-based protocol evidence score .703 gives P diagnoses to all five unexposed P4 configurations, while stronger X scores determine the exposed diagnoses.
Tripling $h_\rho$ or $\tau_{0,\Delta\omega}$ lowers the P score to .528 or .533 and removes these alerts, revealing prior-sensitive allocation among protocol, compatibility and protocol-specific variation.
These settings are sensitivity analyses, not adopted corrections; level scores are not probabilities of unique causes.

\begin{table}[!t]
\centering\small
\setlength{\tabcolsep}{3pt}
\caption{Prior sensitivity: alerts/available configurations.}
\label{tab:prior_variants}
\resizebox{0.8\columnwidth}{!}{%
\begin{tabular}{@{}lrrrr@{}}
\toprule
 & \multicolumn{2}{c}{Code} & \multicolumn{2}{c}{Maths} \\
\cmidrule(lr){2-3}\cmidrule(lr){4-5}
Changed setting & Off-scope & Fault-free & Off-scope & Fault-free \\
\midrule
Default & 0/245 & 0/60 & 5/242 & 0/60 \\
$h_{\Delta\beta}=.50$ & 0/195 & 0/60 & 5/242 & 0/60 \\
$h_{\Delta\beta}=.125$ & 0/245 & 0/60 & 5/242 & 0/60 \\
$h_\rho=.15$ & 0/245 & 0/60 & 0/190 & 0/60 \\
$h_\rho=.05/3$ & 0/190 & -- & 5/242 & 0/60 \\
$\tau_{0,\Delta\omega}\times3$ & 0/195 & 0/60 & 0/242 & 0/60 \\
$\tau_{0,\Delta\omega}/3$ & 0/140 & 0/60 & 5/190 & 0/60 \\
$\tau_{0,v}\times3$ & 0/245 & 0/60 & 5/242 & 0/60 \\
$\tau_{0,v}/3$ & 0/245 & 0/60 & 5/212 & 0/60 \\
$p_0=6$ & 5/245 & -- & 25/242 & 10/60 \\
$p_0=1$ & 0/245 & 0/60 & 5/242 & 0/60 \\
\bottomrule
\end{tabular}}
\end{table}

\noindent
\textit{Missing and reduced evidence.}
Masking 50\% of delivery records uniformly without replacement, in audits alone or both sets of executions, removes their likelihood and safeguard contributions, including denominators.
Three masks per setting yield 71/72 accepted fits, all available exposed diagnoses correct and no fault-free alerts; off-scope alerts per mask are at most one in code and five in mathematics.

Using one audit repetition with all reference repetitions yields twelve accepted fits, all 113 exposed diagnoses correct and no false alerts.
Three sampled task subsets restrict all evidence together while retaining sample-size-dependent prior calibration.
Eleven audit tasks against 22 reference tasks yield 35/36 accepted fits, but off-scope alerts reach 176/245 in code and 126/242 in mathematics, and fault-free alerts reach 48/60 and 30/60.
One code subset has five wrong-level diagnoses and one mathematics subset three abstentions.

With eleven matched tasks, one code subset fails the reference-context check and 28/30 remaining fits pass.
Available exposed diagnoses are all correct, off-scope alerts are zero in code and zero or five in mathematics per subset, and available fault-free conditions have no alerts.
These are subsets of stored observations, not unseen tasks or independent replications.
Task effects are inferred, not known difficulties; fixing them in Appendix~\ref{app:model_identifiability} is a theoretical condition, not an experimental assumption.
Reliable diagnosis under changed task composition or unseen audit tasks remains unestablished.

%%%%%%%%%%%%%%%%%%%%%%%%%%%%%%%%%%%%%%%%%%%%%%%%%%%%%%%%%%%%%%%%%%%%%%%%

%%% The acknowledgments section is defined using the "acks" environment
%%% (rather than an unnumbered section). The use of this environment 
%%% ensures the proper identification of the section in the article 
%%% metadata as well as the consistent spelling of the heading.

\begin{acks}
The authors acknowledge the use of the IRIDIS High Performance Computing Facility, and associated support services at the University of Southampton, in the completion of this work. 
This work was partially funded by the Horizon Europe projects DATAPACT (No. 101189771) and RAISE Suite (No. 101188337).
\end{acks}

%%%%%%%%%%%%%%%%%%%%%%%%%%%%%%%%%%%%%%%%%%%%%%%%%%%%%%%%%%%%%%%%%%%%%%%%

%%% The next two lines define, first, the bibliography style to be 
%%% applied, and, second, the bibliography file to be used.

\clearpage

\balance
\bibliographystyle{ACM-Reference-Format} 
\bibliography{ref}

%%%%%%%%%%%%%%%%%%%%%%%%%%%%%%%%%%%%%%%%%%%%%%%%%%%%%%%%%%%%%%%%%%%%%%%%

\end{document}